\documentclass[11pt,a4paper]{article}
\usepackage[T1]{fontenc}
\usepackage[utf8]{inputenc}
\usepackage[english]{babel}
\usepackage{lmodern,microtype}
\usepackage{amsmath,amssymb,amsthm}
\usepackage[margin=25mm]{geometry}
\usepackage{enumitem,booktabs}
\usepackage{tikz}
\usepackage[hidelinks]{hyperref}
\usepackage[nameinlink,noabbrev]{cleveref}
\newtheorem{theorem}{Theorem}[section]
\newtheorem{lemma}[theorem]{Lemma}

\newtheorem{corollary}[theorem]{Corollary}
\theoremstyle{definition}
\newtheorem{definition}[theorem]{Definition}
\newtheorem{remark}[theorem]{Remark}

\newcommand{\OPT}{w}
\newcommand{\LB}{\operatorname{LB}}
\newcommand{\lvs}{\lambda}
\newcommand{\dist}{\operatorname{dist}}
\newcommand{\WS}{\mathcal W}

\newcommand{\ceil}[1]{\left\lceil #1\right\rceil}
\newcommand{\floor}[1]{\left\lfloor #1\right\rfloor}

\newcommand{\bq}{{\bf q}}
\newcommand{\bk}{{\bf k}}

\newcommand{\bt}{\kappa}

\newcommand\nd{|D|}

\hypersetup{
pdftitle={An Efficient Polynomial-Time Approximation
Scheme for Watching Systems on Interval Graphs},
pdfauthor={Gennaro Cordasco, Luisa Gargano,
Adele A. Rescigno}
}
\title{An Efficient Polynomial-Time Approximation Scheme\\
for Watching Systems on Interval Graphs}
\author{Gennaro Cordasco, Luisa Gargano, Adele A. Rescigno \\
Department of Computer Science\\ University of Salerno, Italy
}
\date{}

\begin{document}
\maketitle

\begin{abstract}
Identifying codes distinguish vertices of a graph by
the code vertices in their closed neighborhoods.
Watching systems generalize this model by allowing
each watcher to monitor a subset of the closed
neighborhood of its location and several watchers
to share a location.
The goal is to minimize the number of watchers
so that every vertex is monitored by a nonempty
set of watchers unique to that vertex.
We present an efficient polynomial-time
approximation scheme (EPTAS) for this problem
on interval graphs.
Given an $n$-vertex interval graph $G$
and $0<\epsilon\le1$, our algorithm
constructs a watching system of size at most
$(1+\epsilon)w(G)$ in time $2^{O(\epsilon^{-4})}n^3\log(n+1)$,
where $w(G)$ is the minimum number of watchers.
The algorithm partitions the graph into blocks of consecutive
breadth-first search layers. For each block, a polynomial-time
relaxation gives a lower bound on the local optimum.
We either repair the relaxed solution by adding at most one
watcher per layer or, when the lower bound is small, solve
the local instance exactly.
We complement this result with explicit
inapproximability bounds.
On split graphs, and hence on chordal
graphs, the problem is NP-hard to approximate
within any factor smaller than $1+1/260$.
Moreover, it is APX-complete on bipartite
graphs of maximum degree three, where it
is NP-hard to approximate within any factor
smaller than $1+1/396$.
We also give a linear-time $5/3$-approximation algorithm
for all graphs of maximum degree at most three.
\end{abstract}

\section{Introduction}
\label{sec:introduction}
Locating faults in a network is a fundamental
monitoring problem. Suppose that watchers are
placed at the vertices of a network, each
monitoring a selected subset of nearby vertices.
When a fault occurs at a vertex, all watchers
monitoring that vertex raise an alarm.
The goal is to minimize the number of watchers
while ensuring that every single fault can be
detected and uniquely located from the set of
watchers raising an alarm.
Watching systems provide a graph-theoretic
framework for this problem, allowing each
watcher to monitor an arbitrary subset of the
closed neighborhood of its location~\cite{AugerEtAl2013}.

Let $G=(V,E)$ be a finite, simple,
undirected graph with $n=|V|$ vertices.
For each vertex $v\in V$, we denote by
$N_G(v)=\{u\in V:(u,v)\in E\}$ its open
neighborhood and by
$N_G[v]=N_G(v)\cup\{v\}$ its closed neighborhood.
We omit the subscript $G$ whenever the
graph is clear from the context.
The degree of $v$ is $d(v)=|N(v)|$, and
the maximum degree of $G$ is
$\Delta=\max_{v\in V}d(v)$.
For standard graph-theoretic terminology, we refer to
\cite{Bollobas1998}. For computational complexity and
NP-completeness, we refer to \cite{GareyJohnson1979}.

\medskip

A \emph{watcher} is a pair $w=(v,Z_w)$, where $v\in V$ is its
\emph{location} and $Z_w\subseteq N[v]$ is its \emph{zone}. 
A \emph{watching system} is a finite set $\WS$ of watchers such that, for every
vertex $v\in V$, the label
\[
L_\WS(v)=\{\,w\in\WS:v\in Z_w\,\}
\]
is nonempty and the labels are pairwise distinct. The \emph{watching number}
$\OPT(G)$ is the minimum cardinality of a watching system for $G$.

The \emph{Watching System problem}
asks, given a graph $G$, to find a watching
system of minimum cardinality.

Several watchers may share a location, and a watcher
need not observe the vertex at which it is located.

Moreover, we can assume that different
watchers have distinct nonempty zones.
That is, for any two distinct watchers
$w=(v,Z_w)$ and $w'=(v',Z_{w'})$,
we may require
\[
Z_w\ne Z_{w'}
\quad\text{and}\quad
Z_w,Z_{w'}\ne\emptyset.
\]
Indeed, a watcher whose zone is empty or
coincides with that of another watcher
can be removed without affecting the
nonemptiness and pairwise distinctness
of the labels.

\paragraph{Related work.}
Auger et al.~\cite{AugerEtAl2013} introduced watching
systems as a generalization of identifying codes~\cite{KarpovskyEtAl1998}.
A set $X\subseteq V$ is an identifying code if the sets
$N_G[v]\cap X$, for $v\in V$, are nonempty and pairwise distinct.
Such a code yields a watching system with one watcher
$(c,N_G[c])$ for each $c\in X$.
Computing a minimum identifying code is NP-hard even on
interval graphs~\cite{FoucaudEtAl2017}.

Auger et al.~\cite[Theorem~12]{AugerEtAl2013} proved that
the decision version of the Watching System problem is
NP-complete on planar graphs of maximum degree three.
A bounded-multiplicity variant, called the
$\beta$-Watching System problem, in which
each vertex can host at most $\beta$ watchers,
was introduced in~\cite{CordascoEtAl2025}
and further studied in~\cite{CordascoEtAlSSRN2026}.
The latter establishes further hardness and
parameterized-complexity results for this
variant and presents a polynomial-time
$O(\log n)$-approximation algorithm for the
classical Watching System problem.

A polynomial-time $2$-approximation algorithm
for the Watching System problem on interval
graphs and NP-hardness results on chordal
and bipartite graphs were established
in~\cite{CordascoEtAl2026}.

More recently, an exact algorithm for computing
the watching number of interval graphs was
proposed in~\cite{quasipoly}.
Given an interval representation, the algorithm
runs in time $
O(n\log n)\Delta^{O(\log\Delta)}$
for $\Delta\ge2$,
yielding a quasi-polynomial-time algorithm
on interval graphs.
A refined analysis of the same algorithm
also establishes polynomial-time solvability
on interval graphs of bounded clique number.

Consequently, NP-hardness of the decision
version of the Watching System problem on
interval graphs under polynomial-time
reductions would imply that every problem
in $\mathrm{NP}$ admits a quasi-polynomial-time
algorithm.
Whether the problem admits an exact
polynomial-time algorithm on interval graphs
remains open.

\paragraph{Our contribution.}
In this paper, we present an EPTAS for the
Watching System problem on interval graphs.
 
We recall that a polynomial-time approximation scheme (PTAS) is an algorithm
that, for any fixed $\epsilon>0$, computes a solution of
cost at most $(1+\epsilon)\OPT(G)$ in polynomial time (though the exponent of $n$ may depend on $1/\epsilon$).
A fully polynomial-time approximation scheme (FPTAS) has
running time which is polynomial in both $n$ and $1/\epsilon$.
An efficient polynomial-time approximation scheme (EPTAS)
has running time $f(1/\epsilon)n^{O(1)}$, where $f$ is a
computable function and the exponent of $n$ is independent
of $\epsilon$~\cite{CesatiTrevisan1997}.
Since placing a watcher $(v,\{v\})$ at
each vertex $v\in V$ yields a watching
system, we have $\OPT(G)\le n$.
Hence, an FPTAS with $\epsilon=1/(n+1)$
would return, in polynomial time, a solution
of integer cost strictly smaller than
$\OPT(G)+1$.
Thus, the existence of an FPTAS is
equivalent to the existence of an exact
polynomial-time algorithm.

Our main result is the following.

\begin{theorem}
\label{thm:main}
For every $0<\epsilon\le1$, a watching
system of cardinality at most
$(1+\epsilon)\OPT(G)$ can be constructed
on any interval graph $G$ in time
$
2^{O(\epsilon^{-4})}n^3\log(n+1).
$
Consequently, the Watching System problem
on interval graphs admits an EPTAS.
\end{theorem}

Section~\ref{sec:hardness} establishes NP-hardness of approximation
within any factor smaller than $1+1/260$ on split graphs,
and hence on chordal graphs (Theorem~\ref{thm:split}),
and smaller than $1+1/396$ on bipartite graphs of maximum
degree three (Theorem~\ref{thm:subcubic-hardness}).
We also give a $(\Delta+2)/3$-approximation algorithm for
graphs of maximum degree $\Delta\ge1$ (Theorem~\ref{thm:degree-approx}).
Together, these results imply APX-completeness on bipartite
graphs of maximum degree three (Corollary~\ref{cor:apx}).

\section{Preliminary results}
Let $G=(V,E)$ be an interval graph.
An interval representation of $G$ can be computed
in $O(n+|E|)$ time~\cite{BoothLueker1976}.
Each vertex $v\in V$ is represented by an interval
$I_v=[\ell_v,r_v]$, where
\[
uv\in E\quad\Longleftrightarrow\quad
I_u\cap I_v\ne\emptyset
\qquad(u\ne v).
\]

The proposed algorithm on interval graphs considers
subproblems in which only a subset $D\subseteq V$
of vertices, called the \emph{demand set},
needs to be identified.

Let $M\subseteq V$ contain one representative of
each distinct inclusion-maximal interval of the
representation. Since these intervals are pairwise
distinct and inclusion-maximal, their left and right
endpoints are strictly increasing in the same order.
We denote this ordering on $M$ and its subsets
by $\prec$.

For every $v\in V$, let $\rho(v)$ be the rightmost
vertex of $M$ observing $v$ (i.e., whose interval
intersects $I_v$), that is,
\[
\rho(v)=\max_{\prec}\{c\in M:v\in N_G[c]\}.
\]
Notice that $\rho(v)$ is well defined, since
every interval is contained in an inclusion-maximal
interval.

For every nonempty demand set $D\subseteq V$,
a vertex $a\in V$ is called a \emph{local anchor}
of $D$ if $a=\rho(v)$ for some $v\in D$.
We denote the set of local anchors of $D$ by
\[
\mathcal A(D)=\{\rho(v):v\in D\}
             =\{a_1,\ldots,a_t\},
\qquad a_1\prec\cdots\prec a_t,
\]
where $t=|\mathcal A(D)|\le |D|$, since each
vertex in $D$ determines exactly one anchor.

\begin{definition}
For every nonempty demand set $D\subseteq V$,
a \emph{local watching system} for $D$
is a set of watchers whose locations
belong to $\mathcal A(D)$ and whose zones
are contained in $D$, such that the labels
of the vertices in $D$ are nonempty and
pairwise distinct.

We denote by $\langle D\rangle$ the
\emph{local instance} of the Watching System
problem with demand set $D$ and allowed
watcher locations $\mathcal A(D)$.

The minimum cardinality of a local watching
system for $D$ is denoted by $\OPT(D)$.
\end{definition}

Notice that $\OPT(D)$ does not necessarily coincide
with the watching number of the induced subgraph
$G[D]$, since local anchors may belong to
$V\setminus D$.


\paragraph{Labels and watching zones.}
A local watching system can equivalently
be specified by assigning to each vertex
$v\in D$ a nonempty label $L(v)$ consisting
of watcher identities located at anchors
observing $v$, provided that all labels
are pairwise distinct.
Indeed, the watching zone of each watcher
$w$ is uniquely determined by
\begin{equation}
Z_w=\{v\in D:w\in L(v)\}.
\label{eq:zones-from-labels}
\end{equation}

Watchers with empty zones or duplicate zones
can subsequently be discarded without affecting
feasibility or increasing the cost.

Since $\rho(v)$ observes $v$ for each $v\in D$, we can
assign each vertex in $D$ to a local anchor observing it.
Let $a_{j_1},\ldots,a_{j_\nu}$ be the distinct anchors
used by this assignment, and let $D_i$ consist of the vertices
assigned to $a_{j_i}$. These sets partition $D$ and satisfy
\begin{equation}
\emptyset\ne D_i\subseteq N_G[a_{j_i}], \quad i=1,\ldots,\nu.
\label{eq:partition}
\end{equation}
We call such a partition $(D_1,\ldots,D_\nu)$,
together with its distinct associated anchors,
a \emph{domination partition} of $D$.

The following lemma establishes two key properties
of local anchors, allowing us to restrict watcher
locations to the anchors of each local instance.

\begin{lemma}
\label{lem:anchors}
For every nonempty demand set $D\subseteq V$,
the following properties hold:
\begin{enumerate}
\item For every $v\in D$, the local anchors
in $\mathcal A(D)$ observing $v$ form a
nonempty consecutive block in the ordering
$\prec$.
\item For every vertex $c\in V$, there exists
an anchor $a\in\mathcal A(D)$ such that
\[
N_G[c]\cap D\subseteq N_G[a].
\]
Consequently, every collection of watchers with
locations in $V$ and zones contained in $D$
can be relocated to anchors in $\mathcal A(D)$
without increasing its cardinality or affecting
the coverage and separation of the vertices in $D$.
\end{enumerate}
\end{lemma}

\begin{proof}
We first observe that, for every $v\in D$,
the vertices of $M$ observing $v$ form
a consecutive block in the ordering $\prec$.
Indeed, let $c,c'\in M$ both observe $v$,
with $c\prec c'$.
For every $u\in M$ satisfying
$c\prec u\prec c'$, we have
\[
\ell_u\le\ell_{c'}\le r_v
\qquad\text{and}\qquad
r_u\ge r_c\ge\ell_v.
\]
Hence $I_u\cap I_v\ne\emptyset$, so $u$
also observes $v$.

Since $\mathcal A(D)$ is an ordered subset
of $M$, the same property holds for the
local anchors.
Moreover, $\rho(v)\in\mathcal A(D)$
observes $v$, so this block is nonempty.
This proves Property~1.

\medskip

We now prove Property~2.
Consider any vertex $c\in V$ and choose
$c'\in M$ such that $I_c\subseteq I_{c'}$.
Then
\[
N_G[c]\subseteq N_G[c'].
\]

Let $S=N_G[c']\cap D$.
If $S=\emptyset$, any anchor in $\mathcal A(D)$
satisfies the desired property.
Otherwise, let
\[
a=\min_{\prec}\{\rho(v):v\in S\}.
\]
Since $c'$ observes every vertex $v\in S$
and $\rho(v)$ is its rightmost observer
in $M$, we have
\[
c'\preceq a\preceq\rho(v)
\qquad\text{for every }v\in S.
\]
Since the vertices of $M$ observing $v$
form a consecutive block containing both
$c'$ and $\rho(v)$, it follows that $a$
also observes $v$.
Therefore,
\[
N_G[c]\cap D
\subseteq N_G[c']\cap D
\subseteq N_G[a].
\]

In particular, every watcher $(c,Z)$ with
$Z\subseteq D$ can be relocated to $(a,Z)$
without changing its zone.

Applying this transformation to every watcher
preserves coverage and separation on $D$.
Any resulting duplicate watchers can be
discarded without affecting these properties.
Hence the number of watchers does not increase,
which proves Property~2.
\end{proof}

In particular, taking $D=V$ in
Lemma~\ref{lem:anchors}, we obtain
$\OPT(G)=\OPT(V)$.

More generally, any subset $S\subseteq D$
dominated by a vertex of $G$ is also dominated
by a local anchor in $\mathcal A(D)$.

By Property~1 of Lemma~\ref{lem:anchors},
for every $v\in D$, the indices of the local
anchors observing $v$ form a nonempty integer
interval, called the \emph{support} of $v$:
\begin{equation}
A(v)=[\alpha_v,\beta_v]
=\{i\in\{1,\ldots,t\}:v\in N_G[a_i]\}.
\label{eq:support}
\end{equation}

The local anchors $\mathcal A(D)$ and the
supports $A(v)$, for all $v\in D$, can be
computed in polynomial time from the interval
representation of $G$. Henceforth, we assume
that they are provided as part of each local
instance $\langle D\rangle$.

A \emph{multiplicity vector} for the local anchors
$a_1,\ldots,a_t$ is a vector
\[
\bk=(k_1,\ldots,k_t)\in\mathbb Z_{\ge0}^{t},
\]
where $k_i$ denotes the number of watchers
located at anchor $a_i$. Its total cost is
$\sum_{i=1}^t k_i$.

Given a multiplicity vector $\bk$, let $W_i$
be the set of $k_i$ distinguishable watchers
located at anchor $a_i$, whose zones are yet
to be assigned.
For every $v\in D$, we denote by
\[
\Sigma_{\bk}(v)=\bigcup_{i\in A(v)}W_i
\]
the set of watchers available to $v$.
We omit the subscript $\bk$ whenever the
multiplicity vector is clear from the context.

\paragraph{Elementary local bounds.}
Since every vertex $v\in D$ is observed by
at least one anchor, placing a watcher with
zone $\{v\}$ at such an anchor for each
$v\in D$ yields a feasible local watching
system. Hence $\OPT(D)\le\nd$.
Conversely, $k$ watchers can assign at most
$2^k-1$ distinct nonempty labels to the
vertices in $D$. Thus $\nd\le 2^k-1$,
and consequently
\[
\ceil{\log_2(\nd+1)}
\le \OPT(D)\le\nd.
\]

\paragraph{Feasibility of a multiplicity vector.}
We now consider the problem of determining
whether a prescribed multiplicity vector
admits a feasible assignment of labels.

To this end, we adapt the polynomial-time
procedure \textsc{ComputeSignatures}
of~\cite[Lemmas~8--9]{CordascoEtAl2026}
to local instances, in which the vertices
to be identified and the allowed watcher
locations need not coincide.

\begin{lemma}
\label{prop:flow}
Let $\langle D\rangle$ be a local instance,
and let $\bk=(k_1,\ldots,k_t)$ be a
nonnegative integer vector with
$k=\sum_{i=1}^t k_i\le\nd$.
There is an algorithm running in
$O(t+k\nd^2\log(\nd+1))$ time that
determines whether there exists a local
watching system with at most $k_i$ watchers
located at each anchor $a_i$ and, if so,
constructs such a system.
\end{lemma}

\begin{proof}

Computing $k$ takes $O(t)$ time.
If $k=0$, the vector is infeasible
since $D$ is nonempty.
Henceforth, assume $k\ge1$.

Let $W=\bigcup_{i=1}^t W_i$ be the set
of the $k$ watcher identities associated
with $\bk$.

Extend the ordering $\prec$ of the anchors
to the watchers, breaking ties arbitrarily
among watchers at the same anchor.
Represent each subset of $W$ by the increasing
sequence of its elements with respect to $\prec$.
For two distinct subsets $L,L'\subseteq W$,
we write $L<_{\mathrm{lex}}L'$ if the sequence
representing $L$ lexicographically precedes
the sequence representing $L'$, where a
proper prefix precedes its extensions.

Let $D=\{v_1,\ldots,v_{\nd}\}$, where
the vertices are ordered by
nondecreasing right endpoints of their
representing intervals, breaking ties
arbitrarily.

Recall that $\Sigma(v)$ denotes the set
of watchers available to $v$.

We apply the greedy label-assignment
procedure of
\cite[Lemma~9]{CordascoEtAl2026}.
Processing $v_1,\ldots,v_{\nd}$ in order,
we assign to each $v_i$ the smallest
nonempty subset of $\Sigma(v_i)$,
according to $<_{\mathrm{lex}}$,
that has not been assigned to any
preceding vertex.
If no such subset exists, the procedure
reports infeasibility.

We prove correctness by showing that
any feasible label assignment can be
transformed into one that agrees with
the greedy procedure, one vertex at
a time. The transformation relies on
the following property of interval
graphs.

Suppose that $i<p$ and that two watcher
identities $w,w'$ satisfy
$w\prec w'$, with $w$ available to $v_p$
and $w'$ available to $v_i$.
Let $a$ and $a'$ be the respective
locations of $w$ and $w'$.
By the ordering of the watchers,
either $a=a'$ or $a\prec a'$, and hence
\[
r_a\le r_{a'},\qquad
r_{v_i}\le r_{v_p}.
\]
Since $w$ is available to $v_p$,
$I_a$ intersects $I_{v_p}$, so
$
\ell_{v_p}\le r_a\le r_{a'}.
$
Similarly, since $w'$ is available
to $v_i$, $I_{a'}$ intersects
$I_{v_i}$, so
$
\ell_{a'}\le r_{v_i}\le r_{v_p}.
$
Consequently, $I_{a'}$ also
intersects $I_{v_p}$, and hence
$w'$ is available to $v_p$.

\medskip

Suppose now that a feasible label
assignment exists. We prove inductively
that it can be chosen to agree with
the greedy assignment on the first
$i$ vertices.

Assume that a feasible label assignment
agrees with the greedy assignment on the
first $i-1$ vertices.
Let $L'_i$ be the label assigned to $v_i$
in this feasible assignment.

Since $L'_i$ has not been assigned to any
preceding vertex, the greedy procedure
can select a label $L_i$ for $v_i$.
By construction,
$L_i\le_{\mathrm{lex}}L'_i$.

If $L_i=L'_i$, nothing needs to be done.
Suppose now that $L_i\ne L'_i$.
If $L_i$ is not used elsewhere in the
feasible assignment, replace $L'_i$
with $L_i$.

Otherwise, $L_i$ is assigned to some
$v_p$ with $p>i$, since the assignments
already agree on the first $i-1$
vertices. We show that $L'_i$ is
available to $v_p$, so the two
labels can be exchanged.

Every watcher in $L'_i\cap L_i$
is available to $v_p$, because
$L_i$ is assigned to $v_p$.
Consider any watcher
$w'\in L'_i\setminus L_i$.
Let $w$ be the smallest watcher in $L_i$.
Since $L_i<_{\mathrm{lex}}L'_i$, we have
$w\preceq\min_{\prec} L'_i\preceq w'$.
As $w'\notin L_i$, equality between $w$ and $w'$ is impossible.
Thus $w\prec w'$.
The watcher $w$ is available to
$v_p$, while $w'$ is available to
$v_i$. By the interval property
established above, $w'$ is also
available to $v_p$.
Thus, $L'_i\subseteq\Sigma(v_p)$, and we
can exchange the labels of $v_i$ and $v_p$
while preserving feasibility.
The resulting assignment agrees with the
greedy procedure on the first $i$ vertices.

Therefore,
the procedure reports feasibility
if and only if a feasible label assignment
exists.

We now analyze the running time.
At step $i$, exactly $i-1$ distinct labels
have already been assigned.
Hence, among the first $i$ nonempty subsets
of $\Sigma(v_i)$ in lexicographic order,
at least one is available, provided that
there are at least $i$ such subsets.
Otherwise, it suffices to examine all
nonempty subsets of $\Sigma(v_i)$.
Thus, at most $i$ candidates are examined.
Let $\Sigma(v_i)=\{w_1,\ldots,w_h\}$,
where $w_1\prec\cdots\prec w_h$ and
$h\le k$.
If $h=0$, the procedure reports infeasibility.
Otherwise, enumerate the increasing sequences
of local indices starting with $(1)$.
If the last index $j$ is less than $h$,
append $j+1$.
Otherwise, delete the last index.
If the resulting sequence is empty, the
enumeration terminates.
Otherwise, increment its last index by one.
These operations give the lexicographic successor by
taking the smallest extension when one exists and
otherwise advancing the rightmost index that can be increased.
For example, for $h=4$, the first six
subsets are represented by the sequences
\[
(1),\ (1,2),\ (1,2,3),\ (1,2,3,4),\
(1,2,4),\ (1,3).
\]
Each successor, including its representation
as a bit vector of length $k$ indexed by
the watchers in $W$, can be generated in
$O(k)$ time.
If assigned labels are stored in a balanced
search tree, each candidate can be checked
in $O(k\log(\nd+1))$ time.
Sorting the vertices takes $O(\nd\log(\nd+1))$ time.
Scanning $W$ for each vertex gives all availability sets
in $O(k\nd)$ time. Since at most $\sum_{i=1}^{\nd}i=O(\nd^2)$
candidates are examined, the total time, including the
initial scan of $\bk$, is $O(t+k\nd^2\log(\nd+1))$.

Finally, \eqref{eq:zones-from-labels} gives the watching
zones in $O(k\nd)$ time. Comparing all pairs of zones
takes $O(k^2\nd)$ time, which is within the stated bound
since $k\le\nd$. Discarding unused identities and duplicate
zones yields the required local watching system.
\end{proof}

\section{An EPTAS for interval graphs}\label{sec:eptas}
We first outline the main ideas of our EPTAS
before presenting the technical details.
We assume that $G$ is connected, since the
watching number is additive over connected
components and their watching systems can be
combined using disjoint watcher identities.

Fix an accuracy parameter $0<\epsilon\le1$,
and set
$
\delta=\frac{\epsilon}{4}, \
\lvs=\ceil{\frac{8}{\epsilon}}.
$
The parameter $\delta$ controls the approximation
guarantee for local instances, while $\lvs$
bounds the number of consecutive BFS layers
in each block.

The algorithm proceeds in four steps.
\begin{enumerate}
\item \textbf{Decompose \(G\) into blocks of bounded BFS depth.}
Choose a vertex $z$ whose interval has minimum
right endpoint, and compute the BFS layers of $G$ rooted at $z$.

For each shift $s=0,\ldots,\lvs-1$,
partition the BFS layers into blocks
of at most $\lvs$ consecutive layers
by shifting the block boundaries by
$s$ layers.

We will show in Lemma~\ref{lem:bfs} that every
nonempty block admits a domination partition
into at most $\lvs$ nonempty parts.

\item \textbf{Form the corresponding local instances.}
For each nonempty block $D$ of each partition,
construct the corresponding local instance
$\langle D\rangle$ by computing its local
anchors $\mathcal A(D)$, the supports $A(v)$
of all vertices $v\in D$, and a domination
partition $(D_1,\ldots,D_\nu)$ with
$\nu\le\lvs$.

Recall that the local anchors need not
belong to $D$.

\item \textbf{Compute approximate local watching systems.}

For each local instance $\langle D\rangle$,
compute a local watching system $\WS_D$
satisfying
\[
|\WS_D|\le(1+\delta)\OPT(D).
\]

To this end, we introduce a polynomial-time
relaxation that provides a lower bound on
$\OPT(D)$.
When the relaxation value is sufficiently
large, a repair procedure transforms an
optimal relaxed solution into a feasible
local watching system with a small additional
cost.
Otherwise, the local instance is solved
exactly. In the latter case, the running time of
the exact algorithm is bounded by
$f(1/\epsilon)|D|^{O(1)}$ for some
computable function $f$.

\item \textbf{Compose the local watching systems.}
For each shift $s$, combine the local watching
systems of the corresponding blocks using
disjoint watcher identities.
Return the resulting watching system of
minimum cardinality among all shifts.

Let $\mathcal D_s$ denote the collection
of nonempty blocks associated with shift $s$.
We will show in Lemma~\ref{lem:boundary}
that there exists a shift $s^*$ such that
\[
\sum_{D\in\mathcal D_{s^*}}\OPT(D)
\le
\left(1+\frac{2}{\lvs}\right)\OPT(G).
\]
Consequently, the watching system returned
by the algorithm has cardinality at most
\[
(1+\delta)
\left(1+\frac{2}{\lvs}\right)\OPT(G)
\le (1+\epsilon)\OPT(G).
\]
\end{enumerate}

The remainder of this section is devoted to
the proof of Theorem~\ref{thm:main}.

Subsections~\ref{sec:relaxation}--\ref{sec:local-algorithm}
develop a $(1+\delta)$-approximation algorithm
for local instances by combining a polynomial-time
relaxation, a repair procedure, and an exact
algorithm for instances with bounded solution size.

Finally, Subsection~\ref{sec:bfs} presents
the BFS decomposition and the shifting argument,
completing the proof of Theorem~\ref{thm:main}.

\subsection{The interval-confinement relaxation and repair}
\label{sec:relaxation}

Let $\langle D\rangle$ be a local instance.
We introduce a relaxation of the local
Watching System problem based on counting
constraints over intervals of local anchors.
Its optimal value provides a lower bound
on $\OPT(D)$, while an optimal solution
serves as the starting point for the
repair procedure developed below.

Recall that, for every $v\in D$, its support
$A(v)=[\alpha_v,\beta_v]$ consists of the
indices of the local anchors observing $v$.

For every $1\le a\le b\le t$, define
\begin{equation}
V_{a,b}=
\{v\in D:A(v)\subseteq[a,b]\}
=\{v\in D:a\le\alpha_v\le\beta_v\le b\}.
\label{eq:confinement}
\end{equation}
Thus, $V_{a,b}$ contains precisely those
vertices of $D$ whose supports are
confined to $[a,b]$.

Consider the integer optimization problem
\begin{equation}
 \begin{aligned}
 \text{minimize}\quad &\sum_{i=1}^t q_i,\\
 \text{subject to}\quad &q_i\in\mathbb Z_{\ge0} \quad(1\le i\le t),\\
 &\sum_{i=a}^b q_i\ge \ceil{\log_2(|V_{a,b}|+1)}\quad(1\le a\le b\le t).
 \end{aligned}
 \label{eq:relaxation}
\end{equation}

We denote the optimal value of
\eqref{eq:relaxation} by $\LB(D)$.
A feasible solution
$\bq=(q_1,\ldots,q_t)$ of
\eqref{eq:relaxation} is called a
\emph{relaxed multiplicity vector},
and its total cost is denoted by
$q=\sum_{i=1}^t q_i$.

The constraints in \eqref{eq:relaxation}
express necessary counting conditions.
Indeed, the vertices in $V_{a,b}$ can
only receive labels consisting of watchers
located at anchors indexed in $[a,b]$.
Hence, these anchors must accommodate
enough watchers to provide at least
$|V_{a,b}|$ distinct nonempty labels.

\begin{lemma}
\label{lem:necessary}
For every local instance $\langle D\rangle$,
$
\LB(D)\le\OPT(D).
$
\end{lemma}

\begin{proof}
Consider any local watching system for $D$
with multiplicity vector
$\bk=(k_1,\ldots,k_t)$.

For every $1\le a\le b\le t$, let
$
k_{a,b}=\sum_{i=a}^b k_i.
$
Since every vertex in $V_{a,b}$ can be
observed only from anchors indexed in $[a,b]$,
its label is a nonempty subset of the
$k_{a,b}$ watchers located at these anchors.

Since the labels are pairwise distinct,
\[
|V_{a,b}|\le 2^{k_{a,b}}-1
\quad\Longrightarrow\quad
k_{a,b}\ge\ceil{\log_2(|V_{a,b}|+1)}.
\]
Thus, the multiplicity vector of every local
watching system satisfies \eqref{eq:relaxation},
and the claim follows.
\end{proof}

The lower bound established in
Lemma~\ref{lem:necessary} need not be tight.
Indeed, a relaxed multiplicity vector need
not admit an assignment of pairwise distinct
nonempty labels to all vertices of $D$,
as the following example shows.

\begin{figure}[ht!]
\centering
\begin{tikzpicture}[x=2.0cm,y=0.4cm]
  \draw[->,gray] (-0.15,0) -- (3.25,0);
  \foreach \x in {0,...,3} {
    \draw[gray] (\x,0.12) -- (\x,-0.12)
      node[below,font=\scriptsize] {\x};
  }

\draw[line width=1.2pt] (0,4.7) -- (1,4.7)
  node[pos=0.1,above,font=\small] {$a_1$};
\draw[line width=1.2pt] (1,6.2) -- (2,6.2)
  node[pos=0.1,above,font=\small] {$a_2$};
\draw[line width=1.2pt] (2,7.7) -- (3,7.7)
  node[pos=0.1,above,font=\small] {$a_3$};

\fill[red] (0.42,4.7) circle (3.2pt)
  node[below=3pt,font=\scriptsize,text=black] {$x$};
\fill[red] (1.36,6.2) circle (3.2pt)
  node[below=3pt,font=\scriptsize,text=black] {$y_1$};
\fill[red] (1.67,6.2) circle (3.2pt)
  node[below=3pt,font=\scriptsize,text=black] {$y_2$};
\fill[red] (2.55,7.7) circle (3.2pt)
  node[below=3pt,font=\scriptsize,text=black] {$z$};

  \fill (0,2.0) circle (2pt);
  \node[font=\small,anchor=south] at (0,2.0) {$u_0$};

  \fill (1,3.3) circle (2pt);
  \node[font=\small,anchor=south] at (1,3.3) {$u_1$};

  \fill (2,2.0) circle (2pt);
  \node[font=\small,anchor=south] at (2,2.0) {$u_2$};

  \fill (3,3.3) circle (2pt);
  \node[font=\small,anchor=south] at (3,3.3) {$u_3$};
\end{tikzpicture}
\caption{An interval graph. Thick segments are
the three local anchor locations $a_1,a_2,a_3$, while the remaining vertices
are point intervals. The red dots are the
four watchers $x,y_1,y_2,z$ of an optimal solution: one at $a_1$, two at $a_2$, and one at $a_3$.}
\label{fig:relaxation-gap}
\end{figure}
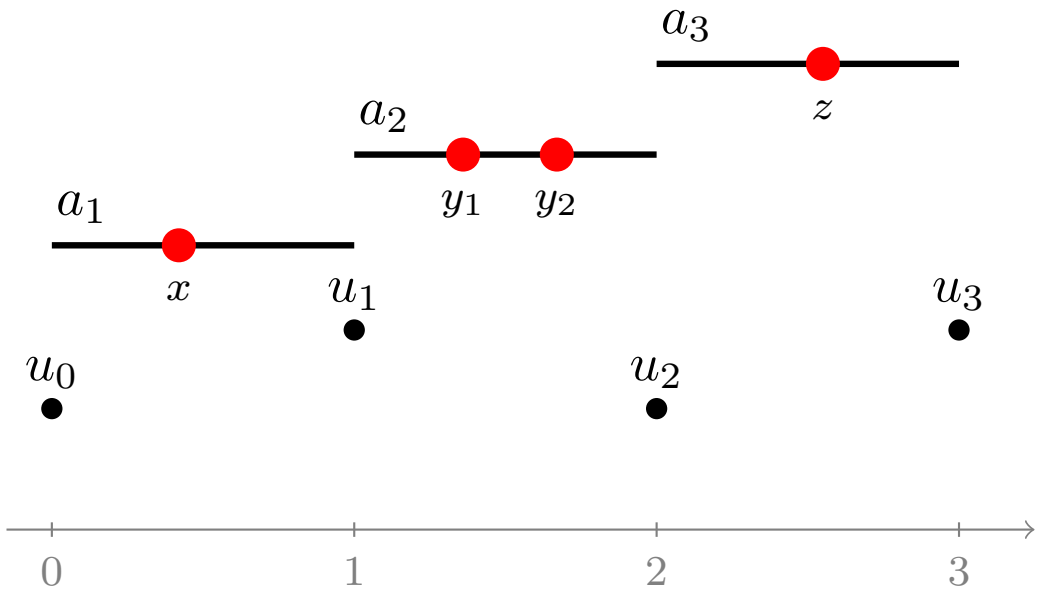

\paragraph{Example.}
In Figure~\ref{fig:relaxation-gap}, we take
$D=V=\{u_0,a_1,u_1,a_2,u_2,a_3,u_3\}$
and use the interval representation
\[
\begin{aligned}
 I_{u_0}&=[0,0],& I_{a_1}&=[0,1],& I_{u_1}&=[1,1],& I_{a_2}&=[1,2],\\
 I_{u_2}&=[2,2],& I_{a_3}&=[2,3],& I_{u_3}&=[3,3].
\end{aligned}
\]
The local anchors are $a_1,a_2,a_3$, in this
order, and the supports of the seven vertices are
\[
\begin{aligned}
A(u_0)&=\{1\},&
A(a_1)&=\{1,2\},&
A(u_1)&=\{1,2\},\\
A(a_2)&=\{1,2,3\},&
A(u_2)&=\{2,3\},&
A(a_3)&=\{2,3\},&
A(u_3)&=\{3\}.
\end{aligned}
\]
The multiplicity vector
\[
(q_1,q_2,q_3)=(1,1,1)
\]
satisfies all constraints of \eqref{eq:relaxation}.
Indeed, the sets
$V_{1,1}$ and $V_{3,3}$ each require one
watcher, while $V_{1,2}$ and $V_{2,3}$ each require two watchers in the corresponding pairs
of locations. Finally, $V_{1,3}=D$
requires three watchers. Hence,
\[
\LB(D)=3.
\]

Moreover, $(1,1,1)$ is the unique feasible
multiplicity vector for the relaxation
of total cost three. Indeed, the constraints
for $V_{1,1}$ and $V_{3,3}$ require
$q_1,q_3\ge1$, while those for
$V_{1,2}$ and $V_{2,3}$ require
$q_1+q_2\ge2$ and $q_2+q_3\ge2$. Together with $q_1+q_2+q_3=3$, these
inequalities imply $q_1=q_2=q_3=1$.
Nevertheless, three watchers cannot identify
all seven vertices.
Indeed, let $x,y,z$ denote the watchers
located at $a_1,a_2,a_3$, respectively.
Although all seven nonempty subsets of
$\{x,y,z\}$ are available as labels
for $a_2$, the six vertices in
$X=D\setminus\{a_2\}$ can collectively
receive only the following five labels:
\[
\{x\},\quad \{y\},\quad \{x,y\},\quad
\{z\},\quad \{y,z\}.
\]
Thus, no assignment of pairwise distinct
nonempty labels exists for this multiplicity
vector.

Four watchers suffice. Indeed, let $x$ be a watcher
located at $a_1$, let $y_1,y_2$ be watchers located at $a_2$, and let $z$ be a watcher located at $a_3$.
Assign to $u_0,a_1,u_1,a_2,u_2,a_3,u_3$,
respectively, the labels
\[
\{x\},\ \{y_1\},\ \{x,y_1\},\
\{y_1,y_2\},\ \{y_2\},\
\{y_2,z\},\ \{z\}.
\]
These labels are nonempty, pairwise distinct,
and compatible with the watcher locations.
Therefore,
\[
\LB(D)=3<4=\OPT(D).
\]

\paragraph{Computing an optimal relaxed
multiplicity vector.}
\begin{lemma}
\label{prop:relaxation}
For every local instance $\langle D\rangle$,
$
\LB(D)\ge\ceil{\log_2(\nd+1)}.
$
Moreover, $\LB(D)$ and an optimal relaxed
multiplicity vector can be computed in
$O(t^2+\nd)$ time.
\end{lemma}

\begin{proof}
Since $V_{1,t}=D$, the constraint
corresponding to $[1,t]$ in
\eqref{eq:relaxation} immediately gives
\[
\LB(D)\ge\ceil{\log_2(\nd+1)}.
\]

For every $1\le a\le b\le t$, let
$
d_{a,b}=\ceil{\log_2(|V_{a,b}|+1)}.
$
Define the prefix sums
\[
Q_0=0,\qquad Q_i=\sum_{j=1}^i q_j,
\quad i=1,\ldots,t.
\]
In terms of the integer variables
$Q_0,\ldots,Q_t$, with $Q_0=0$,
the constraints in \eqref{eq:relaxation}
are equivalent to
\[
Q_b\ge Q_{a-1}+d_{a,b},
\qquad 1\le a\le b\le t.
\]
Indeed, the constraints with $a=b=i$
also ensure that $Q_i\ge Q_{i-1}$,
since $d_{i,i}\ge0$.
The objective is to minimize $Q_t$.

Consider the directed acyclic graph on
vertices $\{0,\ldots,t\}$ having an arc
$(a-1,b)$ of weight $d_{a,b}$ for every
$1\le a\le b\le t$.

Let $Q'_i$ denote the maximum weight of a
path from $0$ to $i$.
Setting $Q'_0=0$, these values can be
computed using the recurrence
\[
Q'_i=
\max_{0\le j<i}
\{Q'_j+d_{j+1,i}\},
\qquad i=1,\ldots,t.
\]
Processing the vertices in increasing order
takes $O(t^2)$ time.

By construction,
\[
Q'_b\ge Q'_{a-1}+d_{a,b}
\]
for every $1\le a\le b\le t$.
Since all arc weights are nonnegative
integers, setting
\[
q_i=Q'_i-Q'_{i-1},
\qquad i=1,\ldots,t,
\]
yields a feasible relaxed multiplicity vector.

Conversely, for any feasible prefix vector
$(Q_0,\ldots,Q_t)$, each arc $(u,v)$ of
weight $w$ imposes $Q_v\ge Q_u+w$.
Summing these inequalities along any path
$P$ from $0$ to $i$ gives
$Q_i\ge w(P)$, where $w(P)$ denotes
the total weight of $P$.
Taking the maximum over all such paths
yields $Q_i\ge Q'_i$.
In particular, $Q_t\ge Q'_t$, proving
the optimality of the constructed vector.

It remains to compute all values $|V_{a,b}|$.
Define the matrix
$(\mu_{i,j})_{1\le i,j\le t}$ by
\[
\mu_{i,j}
=
|\{v\in D:\alpha_v=i,\ \beta_v=j\}|.
\]
The matrix can be initialized in $O(t^2)$
time and populated in $O(\nd)$ time.
For every $1\le a\le b\le t$, we have
\[
|V_{a,b}|=
\sum_{i=a}^{t}\sum_{j=1}^{b}\mu_{i,j}.
\]
Thus, all values $|V_{a,b}|$ can be computed
in $O(t^2)$ additional time using two-dimensional cumulative sums.
The values $\ceil{\log_2(r+1)}$ for $0\le r\le\nd$ can
be tabulated in $O(\nd)$ time by tracking powers of two.
The overall running time is therefore $O(t^2+\nd)$.
\end{proof}

\paragraph{Repairing the relaxation.}
As illustrated by the example in
Figure~\ref{fig:relaxation-gap},
the relaxation captures the necessary
counting constraints associated with
intervals of local anchors, but does
not guarantee that pairwise distinct
nonempty labels can be assigned to
all vertices of $D$.

We now show that adding at most one watcher
for each part of a domination partition
is sufficient to restore feasibility.
To this end, we recall Hall's theorem
in its standard bipartite-graph formulation.

\medskip
\noindent
\textbf{Hall's Theorem}~\cite{Hall1935}.
\emph{A bipartite graph $H=(U\cup Z,E)$,
with parts $U$ and $Z$, admits a matching
saturating $U$ if and only if
\begin{equation}
|N_H(X)|\ge |X|
\qquad\text{for every }X\subseteq U.
\label{eq:hall}
\end{equation}}

In the example of
Figure~\ref{fig:relaxation-gap}, under
the multiplicity vector $\bq=(1,1,1)$,
the union of the families of available
nonempty labels has cardinality seven.
However, the six vertices in
$X=D\setminus\{a_2\}$ collectively
have access to only five distinct
nonempty labels, thus violating
Hall's condition~\eqref{eq:hall}.

\begin{lemma}
\label{prop:repair}
Let $\bq=(q_1,\ldots,q_t)$ be a relaxed
multiplicity vector of total cost $q$
for a local instance $\langle D\rangle$.
Given a domination partition
$(D_1,\ldots,D_\nu)$ of $D$ satisfying
\eqref{eq:partition}, a local watching
system of cardinality at most $q+\nu$
can be constructed in polynomial time.
\end{lemma}

\begin{proof}
If $q+\nu\ge\nd$, the claim follows from
the elementary upper bound $\OPT(D)\le\nd$
and its corresponding construction.
Hence, assume that $q+\nu<\nd$.

Place $q_i$ distinguishable watchers at
each local anchor $a_i$, for $i=1,\ldots,t$.
We call these $q$ watchers \emph{base watchers}.
Their zones will be determined by the
assignment of labels.

For each part $D_e$ of the domination
partition, place one additional watcher $y_e$
at the corresponding anchor $a_{j_e}$
dominating $D_e$, as in~\eqref{eq:partition}.
Thus, every vertex in $D_e$ can use $y_e$
in its label.

Let $\bq'=(q'_1,\ldots,q'_t)$ denote the
resulting augmented multiplicity vector,
where
\[
q'_i=
\begin{cases}
q_i+1 & \text{if } i\in\{j_1,\ldots,j_\nu\},\\
q_i   & \text{otherwise}.
\end{cases}
\]
Clearly, $\bq'$ has total cost $q+\nu$.

Let $p_1<\cdots<p_s$ be the indices of
the anchors with positive multiplicity
in $\bq$, and set $p_0=0$ and $p_{s+1}=t+1$.
For every $v\in D$, define
\[
P(v)=A(v)\cap\{p_1,\ldots,p_s\}.
\]
By Property~1 of Lemma~\ref{lem:anchors},
$P(v)$ is a consecutive block in the
ordering of the positive-multiplicity anchors.
Moreover, $P(v)$ is nonempty.
Indeed, otherwise the constraint in
\eqref{eq:relaxation} corresponding to
$A(v)=[\alpha_v,\beta_v]$ would be violated,
since $v\in V_{\alpha_v,\beta_v}$.

For every $v\in D$, let
\[
\mathcal L(v)=
2^{\Sigma_{\bq'}(v)}\setminus\{\emptyset\}
\]
be the family of all nonempty labels
available to $v$ under the augmented
multiplicity vector $\bq'$.
For every $X\subseteq D$, let
\[
\mathcal L(X)=\bigcup_{v\in X}\mathcal L(v).
\]

Consider the bipartite graph
$H=(D\cup\mathcal L(D),E_H)$, where
\[
E_H=\{(v,L):v\in D,\ L\in\mathcal L(v)\}.
\]
A matching saturating $D$ in $H$ corresponds
to an assignment of pairwise distinct
nonempty labels to all vertices of $D$.

Since $N_H(X)=\mathcal L(X)$ for every
$X\subseteq D$, by Hall's theorem it
suffices to verify condition~\eqref{eq:hall},
that is,
\begin{equation}
|\mathcal L(X)|\ge |X|
\qquad\text{for every }X\subseteq D.
\label{eq:repair-hall}
\end{equation}

Let $X\subseteq D$ be nonempty, and let
$\mathcal B_X$ be the family of distinct
inclusion-maximal sets among
$\{P(v):v\in X\}$.

For each $B\in\mathcal B_X$, write
$
B=\{p_i,\ldots,p_j\}
$
and define
$
Q(B)=\sum_{h=i}^{j}q_{p_h}.
$
Consider the extended interval
\[
J_B=[p_{i-1}+1,p_{j+1}-1].
\]

For every $v\in X$ with $P(v)\subseteq B$,
we have $A(v)\subseteq J_B$.
Indeed, $A(v)$ is an integer interval
containing at least one index in $B$
and no positive-multiplicity index outside
$B$.

Since the total multiplicity of the anchors
indexed by $J_B$ under $\bq$ is exactly
$Q(B)$,
the corresponding constraint in
\eqref{eq:relaxation} gives
\[
|\{v\in X:P(v)\subseteq B\}|
\le |V_{p_{i-1}+1,p_{j+1}-1}|
\le 2^{Q(B)}-1.
\]

Every set $P(v)$, with $v\in X$, is contained
in at least one member of $\mathcal B_X$.
Consequently,
\begin{equation}
|X|\le
\sum_{B\in\mathcal B_X}
\left(2^{Q(B)}-1\right).
\label{eq:repair-count}
\end{equation}

Order the base watchers according to the
ordering of their anchors, breaking ties
arbitrarily.

For every $B\in\mathcal B_X$, choose a
representative $v_B\in X$ such that
$P(v_B)=B$.
Let $W_B$ be the set of base watchers
located at anchors indexed by $B$, and
let $b_B$ be the first watcher in $W_B$.
Let $e_B$ be the unique index such that
$v_B\in D_{e_B}$.

To obtain pairwise disjoint families of
labels associated with the blocks in
$\mathcal B_X$, we require each label
associated with $B$ to contain its first
base watcher $b_B$.
This requirement leaves only
$2^{Q(B)-1}$ choices among the subsets
of $W_B$, which may be insufficient
to match the bound in
\eqref{eq:repair-count}.
The additional watcher $y_{e_B}$
compensates for this loss by doubling
the number of available choices.

Consider the family
\[
\mathcal F_B=
\{L\subseteq W_B\cup\{y_{e_B}\}:
b_B\in L\}.
\]
Since $P(v_B)=B$ and $v_B\in D_{e_B}$,
we have
$
W_B\cup\{y_{e_B}\}
\subseteq\Sigma_{\bq'}(v_B).$
Consequently,
$\mathcal F_B\subseteq\mathcal L(v_B)$
and
\begin{equation}
|\mathcal F_B|
=2^{Q(B)-1}\cdot 2
=2^{Q(B)}.
\label{eq:repair-family-size}
\end{equation}

Since the members of $\mathcal B_X$ are
distinct inclusion-maximal consecutive
blocks, they have pairwise distinct left
endpoints.
Consequently, their first base watchers
$b_B$ are pairwise distinct.

Moreover, every label in $\mathcal F_B$
has $b_B$ as its first base watcher.
It follows that the families $\mathcal F_B$,
for $B\in\mathcal B_X$, are pairwise disjoint.

Since $\mathcal F_B\subseteq\mathcal L(v_B)$
for every $B\in\mathcal B_X$ and the families
$\mathcal F_B$ are pairwise disjoint, we obtain
\[
|\mathcal L(X)|
\ge\left|\bigcup_{B\in\mathcal B_X}\mathcal F_B\right|
=\sum_{B\in\mathcal B_X}|\mathcal F_B|
=\sum_{B\in\mathcal B_X}2^{Q(B)}
\ge\sum_{B\in\mathcal B_X}
       \left(2^{Q(B)}-1\right)
\ge |X|,
\]
where the second equality follows from
\eqref{eq:repair-family-size} and the last
inequality follows from \eqref{eq:repair-count}.

Thus, condition~\eqref{eq:repair-hall} holds.
By Hall's theorem, $H$ admits a matching
saturating $D$, and hence all vertices
of $D$ can be assigned pairwise distinct
nonempty labels.

Although $H$ may have exponentially many
vertices, we do not need to construct it
explicitly.
Indeed, since $\bq'$ has total cost
$q+\nu<\nd$, Lemma~\ref{prop:flow}
allows us to construct such an assignment
in $O((q+\nu)\nd^2\log(\nd+1))$ time, since $t\le\nd$
and $q+\nu\ge1$.
The watching zones obtained from
\eqref{eq:zones-from-labels} yield a local
watching system of cardinality at most
$q+\nu$.
\end{proof}

\begin{corollary}
\label{thm:additive-gap}
Let $\langle D\rangle$ be a local instance
admitting a domination partition into
$\nu$ nonempty parts. Then
\[
\LB(D)\le\OPT(D)\le\LB(D)+\nu.
\]
\end{corollary}

\begin{proof}
The lower bound follows from
Lemma~\ref{lem:necessary}.
Applying Lemma~\ref{prop:repair} to an
optimal relaxed multiplicity vector yields
the upper bound.
\end{proof}

\begin{remark}
The preceding result also yields a
polynomial-time $2$-approximation algorithm
for the Watching System problem on interval
graphs, recovering the approximation guarantee
of~\cite{CordascoEtAl2026}.

Indeed, the positive-multiplicity anchors
of an optimal relaxed multiplicity vector
dominate $D$ and therefore induce a
domination partition into at most $\LB(D)$
nonempty parts.
By Lemma~\ref{prop:repair}, a local watching
system of cardinality at most
\[
2\LB(D)\le2\OPT(D)
\]
can be constructed in polynomial time.
Taking $D=V$ proves the claim.
\end{remark}

\subsection{Exact optimization of local instances}
\label{sec:small}
We now develop an exact algorithm for local
instances with a bounded solution size.

Although the feasibility of a prescribed
multiplicity vector can be tested in polynomial
time by Lemma~\ref{prop:flow}, the number
of candidate multiplicity vectors can be
exponential.
We exploit an upper bound on the optimal
solution size to limit the number of vectors
to be enumerated.

\begin{lemma}
\label{lem:exact-bounded}
Let $\langle D\rangle$ be a local instance,
and let $\bt$ be an integer satisfying
$
\OPT(D)\le\bt\le\nd.
$
An optimal local watching system can be
computed in
$
O\bigl((\nd+1)^{\bt}\nd^3
\log(\nd+1)\bigr)
$
time.
\end{lemma}

\begin{proof}
Since $\OPT(D)\le\bt$, there exists an
optimal local watching system whose
multiplicity vector on the $t\le\nd$
local anchors has total cost at most $\bt$.

We enumerate all nonnegative integer
multiplicity vectors of total cost at most
$\bt$, in nondecreasing order of their
total cost.
For each vector, we apply
Lemma~\ref{prop:flow} to test its feasibility.

Every feasible vector has cost at least $\OPT(D)$,
since the system returned by Lemma~\ref{prop:flow}
uses at most that many watchers. The vector of an optimal
system is among those enumerated, so the first feasible
vector has cost $\OPT(D)$ and yields an optimal system.

By the stars-and-bars formula~\cite{StanleyEC1},
the number of candidate vectors is
\[
\binom{t+\bt}{\bt}
=\prod_{i=1}^{\bt}
\left(1+\frac{t}{i}\right)
\le(t+1)^{\bt}
\le(\nd+1)^{\bt}.
\]

Each vector can be generated in $O(\nd)$
time.
Since $\bt\le\nd$, Lemma~\ref{prop:flow}
implies that feasibility testing and
construction of the watching zones take
$O(\nd^3\log(\nd+1))$ time per vector.
Therefore, the overall running time is
\[
O\bigl((\nd+1)^{\bt}\nd^3
\log(\nd+1)\bigr).
\]
\end{proof}

\newcommand{\qo}{q_0}
\subsection{Approximation of local instances}
\label{sec:local-algorithm}

We now combine the additive approximation
guarantee of Corollary~\ref{thm:additive-gap}
with the exact algorithm of
Lemma~\ref{lem:exact-bounded} to obtain
an approximation scheme for local instances
admitting a domination partition of bounded
size.

The main idea is to distinguish two cases
according to the optimal value of the
relaxation.
When this value is sufficiently large,
the additional cost of repairing an optimal
relaxed multiplicity vector is small
relative to the optimum.
Otherwise, the additive upper bound allows us to solve the local instance
exactly by bounding both its size and the number of
watchers that need to be considered.

\begin{theorem}
\label{thm:local}
Let $\langle D\rangle$ be a local instance,
and let $(D_1,\ldots,D_\nu)$ be a given
domination partition of $D$ satisfying
\eqref{eq:partition}.
For every $0<\delta\le1$, let
$
\qo=\ceil{{\nu}/{\delta}}.
$
A local watching system of cardinality
at most $(1+\delta)\OPT(D)$ can be
constructed in
$
O\bigl(2^{2\qo^2}\nd^3\log(\nd+1)\bigr)
$
time.
\end{theorem}

\begin{proof}
By Lemma~\ref{prop:relaxation}, we can
compute an optimal relaxed multiplicity
vector $\bq$ of total cost $q=\LB(D)$
in $O(t^2+\nd)=O(\nd^2)$ time.

We distinguish two cases.

\medskip
\noindent
\textbf{Case 1.} $q\ge\qo$.

By Lemma~\ref{prop:repair}, we can construct
a local watching system $\WS_D$ of
cardinality at most $q+\nu$.
Since
$
q\ge\qo=\ceil{{\nu}/{\delta}},
$
we have $\nu\le\delta q$.
Consequently,
\[
|\WS_D|
\le q+\nu
\le (1+\delta)q
\le (1+\delta)\OPT(D),
\]
where the last inequality follows from
Lemma~\ref{lem:necessary}.

By the construction in the proof of
Lemma~\ref{prop:repair}, this case takes
$O(\nd^3\log(\nd+1))$ time.

\medskip
\noindent
\textbf{Case 2.} $q<\qo$.

By Corollary~\ref{thm:additive-gap}
and the elementary upper bound
$\OPT(D)\le\nd$, we have
\[
\OPT(D)\le\min\{\nd,q+\nu\}.
\]
Thus, setting
$
\bt=\min\{\nd,q+\nu\},
$
we can apply Lemma~\ref{lem:exact-bounded}
to compute an optimal local watching system.

It remains to bound the running time
of the exact algorithm.
By Lemma~\ref{prop:relaxation},
$
\nd+1\le 2^q<2^{\qo}.
$
Moreover, since $q<\qo$ and
$\nu\le\delta\qo$, we have
$
\bt\le q+\nu
<(1+\delta)\qo
\le 2\qo,
$
where the last inequality follows from
$\delta\le1$.

Consequently,
$
(\nd+1)^{\bt}
\le 2^{q\bt}
<2^{2\qo^2}.
$
By Lemma~\ref{lem:exact-bounded},
the running time of the exact algorithm
is therefore
\[
O\bigl(2^{2\qo^2}\nd^3\log(\nd+1)\bigr).
\]

Combining the two cases proves the theorem.
\end{proof}

\subsection{BFS decomposition and shifting}
\label{sec:bfs}
We now show how to decompose $G$ into
blocks of consecutive BFS layers so that
each block admits a domination partition
of bounded size.
This allows us to apply
Theorem~\ref{thm:local} to each block.
A shifting argument will then bound the
additional cost incurred by solving the
blocks independently.

Let $z$ be a vertex whose interval has
minimum right endpoint, and consider a BFS
of $G$ rooted at $z$.
For every integer $i$, let
\[
V_i=\{v\in V:\dist(z,v)=i\}
\]
denote the $i$-th BFS layer, with the
convention that $V_i=\emptyset$ whenever
$i$ lies outside the range of BFS distances.

\begin{lemma}
\label{lem:bfs}
Let $G$ be a connected interval graph,
and let $\lvs\ge1$ be an integer.
Every nonempty union $D$ of at most
$\lvs$ consecutive BFS layers admits
a domination partition into at most
$\lvs$ nonempty parts.
Moreover, such a partition can be
computed in polynomial time.
\end{lemma}

\begin{proof}
For every $i\ge0$, let
$
\mathcal B_i=\bigcup_{j=0}^{i}V_j
$
be the BFS ball of radius $i$ centered at
$z$, and let
$
R_i=\max_{v\in\mathcal B_i}r_v 
$
be the rightmost endpoint among all
intervals corresponding to vertices in $\mathcal B_i$.
Choose a vertex $b_i\in\mathcal B_i$
such that $r_{b_i}=R_i$.
In particular, $b_0=z$ and $R_0=r_z$.

We first observe that, for every $i\ge1$,
\begin{equation}
\mathcal B_i=
\{v\in V:\ell_v\le R_{i-1}\}.
\label{eq:balls}
\end{equation}
Indeed, since $G[\mathcal B_{i-1}]$
is connected, the union of the intervals
representing its vertices is itself an
interval with right endpoint $R_{i-1}$.
Moreover, this interval contains $I_z$,
and $r_v\ge r_z$ for every $v\in V$
by the choice of $z$.
Thus, $I_v$ intersects at least one interval
corresponding to a vertex in
$\mathcal B_{i-1}$ if and only if
$\ell_v\le R_{i-1}$, proving
\eqref{eq:balls}.

We next show that every BFS layer is
dominated by a single vertex.
Clearly, $V_0\cup V_1\subseteq N_G[z]$.

For every $i\ge2$ and every $v\in V_i$,
\eqref{eq:balls} gives
$
R_{i-2}<\ell_v\le R_{i-1}.
$
Since $b_{i-1}\in\mathcal B_{i-1}$,
we also have
$
\ell_{b_{i-1}}\le R_{i-2}
<\ell_v\le R_{i-1}=r_{b_{i-1}}.
$
Hence, $I_v$ intersects $I_{b_{i-1}}$,
and therefore
\[
V_i\subseteq N_G[b_{i-1}].
\]

By Property~2 of Lemma~\ref{lem:anchors},
each BFS layer contained in $D$ is
dominated by a local anchor in
$\mathcal A(D)$.
Assign each such layer to one of its
dominating local anchors and merge layers
assigned to the same anchor.
Since $D$ consists of at most $\lvs$
consecutive layers, this yields a domination
partition into at most $\lvs$ nonempty parts.

The partition can be computed in polynomial
time by identifying, for each layer,
a local anchor dominating all its vertices.
\end{proof}

\paragraph{Shifting of local systems.}
We apply a shifting technique, following
the approach of Baker~\cite{Baker1994}
and Hochbaum and Maass~\cite{HochbaumMaass1985},
to the BFS layers of $G$.
We show that, for at least one shift,
the sum of the local optima is close
to the global optimum.
We also prove that local watching systems
can be combined into a feasible global
watching system.

Fix an integer $\lvs\ge2$. For a shift
$s\in\{0,\ldots,\lvs-1\}$ and
$j\in\mathbb Z$, define
\begin{equation}
D_{s,j}=
\bigcup_{i=s+j\lvs}^{s+(j+1)\lvs-1}V_i.
\label{eq:blocks}
\end{equation}
Let $\mathcal D_s$ denote the collection
of nonempty blocks associated with shift
$s$.
Clearly, $\mathcal D_s$ is a partition of
$V$.

For every $D\in\mathcal D_s$, consider the
local instance $\langle D\rangle$.
Recall that its local anchors need not
belong to $D$.
By Lemma~\ref{lem:bfs}, we can compute
a domination partition of $D$ into
$\nu\le\lvs$ nonempty parts.
Hence, Theorem~\ref{thm:local} applies
to every such instance.

\begin{lemma}
\label{lem:boundary}
There exists a shift
$s\in\{0,\ldots,\lvs-1\}$ such that
\begin{equation}
\sum_{D\in\mathcal D_s}\OPT(D)
\le
\left(1+\frac{2}{\lvs}\right)\OPT(G).
\label{eq:boundary-bound}
\end{equation}
\end{lemma}

\begin{proof}
Let $\WS^*$ be an optimal watching system
for $G$, and fix a shift $s$.

For every block $D\in\mathcal D_s$,
we construct a local watching system
by restricting the zones of the watchers
in $\WS^*$ to $D$.
More precisely, for every watcher
$w=(c,Z_w)\in\WS^*$ such that
$Z_w\cap D\ne\emptyset$, we create a copy
with location $c$ and zone $Z_w\cap D$.

Since this restriction preserves the
coverage and separation of the vertices
in $D$, the resulting labels are nonempty
and pairwise distinct.
By Property~2 of Lemma~\ref{lem:anchors},
the copies can be relocated to local
anchors in $\mathcal A(D)$ without
affecting feasibility or increasing
their number.
Consequently,
\begin{equation}
\OPT(D)\le
|\{w\in\WS^*:Z_w\cap D\ne\emptyset\}|.
\label{eq:block-copy-bound}
\end{equation}

Consider now a watcher $w=(c,Z_w)\in\WS^*$
with $c\in V_i$.
By the properties of BFS layers,
\[
Z_w\subseteq N_G[c]\subseteq
V_{i-1}\cup V_i\cup V_{i+1}.
\]
Thus, for any fixed shift, the zone of $w$
intersects at most two blocks, since
$\lvs\ge2$.
Moreover, it can intersect two blocks only
if a block boundary separates $V_{i-1}$
from $V_i$ or $V_i$ from $V_{i+1}$.

By \eqref{eq:blocks}, a boundary between
two consecutive layers $V_{h-1}$ and $V_h$
occurs precisely when
$s\equiv h\pmod{\lvs}$.
Thus, each of the two possible boundaries
occurs in exactly one of the $\lvs$ shifts.
Hence, over all shifts, $w$ contributes
at most $\lvs+2$ copies.

Summing \eqref{eq:block-copy-bound}
over all blocks and shifts, we obtain
\[
\sum_{s=0}^{\lvs-1}
\sum_{D\in\mathcal D_s}\OPT(D)
\le(\lvs+2)|\WS^*|
=(\lvs+2)\OPT(G).
\]
Averaging over the $\lvs$ shifts shows
that \eqref{eq:boundary-bound} holds
for at least one shift $s$.
\end{proof}

\paragraph{Composition of local systems.}
For a fixed shift $s$, the local watching
systems associated with the blocks in
$\mathcal D_s$ can be combined into a
global watching system by using disjoint
sets of watcher identities, even when
watchers associated with different blocks
share the same location.

Indeed, vertices within the same block
retain their distinct nonempty labels,
while vertices in different blocks have
nonempty labels involving disjoint sets
of watchers.

\begin{proof}[Proof of Theorem~\ref{thm:main}]
Fix $0<\epsilon\le1$ and set
\begin{equation}
\delta=\frac{\epsilon}{4},
\qquad
\lvs=\ceil{\frac{8}{\epsilon}}.
\label{eq:parameters}
\end{equation}

Compute the BFS layers of $G$ rooted at
a vertex $z$ whose interval has minimum
right endpoint.
For every shift $s=0,\ldots,\lvs-1$,
construct the corresponding partition
$\mathcal D_s$ defined by~\eqref{eq:blocks}.

For each $D\in\mathcal D_s$, compute its
local anchors, the supports of its vertices,
and a domination partition into
$\nu_D\le\lvs$ nonempty parts, as guaranteed
by Lemma~\ref{lem:bfs}.
Apply Theorem~\ref{thm:local} with accuracy
parameter $\delta$ to obtain a local
watching system $\WS_D$ satisfying
\begin{equation}
|\WS_D|\le(1+\delta)\OPT(D).
\label{eq:global-local-bound}
\end{equation}

For each shift $s$, combine the local
watching systems into a global watching
system $\WS_s$ as described above.
Return a watching system $\WS$ of minimum
cardinality among the $\lvs$ resulting
watching systems.

\medskip
\noindent
\textbf{Approximation guarantee.}
By Lemma~\ref{lem:boundary}, there exists
a shift $s^*$ such that
\[
\sum_{D\in\mathcal D_{s^*}}\OPT(D)
\le
\left(1+\frac{2}{\lvs}\right)\OPT(G).
\]
Consequently, by \eqref{eq:global-local-bound},
\[
|\WS|
\le|\WS_{s^*}|
=\sum_{D\in\mathcal D_{s^*}}|\WS_D|
\le(1+\delta)
\sum_{D\in\mathcal D_{s^*}}\OPT(D)
\le(1+\delta)
\left(1+\frac{2}{\lvs}\right)\OPT(G).
\]
By \eqref{eq:parameters} and since
$0<\epsilon\le1$, we have
\[
(1+\delta)\left(1+\frac{2}{\lvs}\right)
\le\left(1+\frac{\epsilon}{4}\right)^2
=1+\frac{\epsilon}{2}
+\frac{\epsilon^2}{16}
\le1+\epsilon.
\]
Thus, the algorithm returns a watching
system of cardinality at most
$(1+\epsilon)\OPT(G)$.

\medskip
\noindent
\textbf{Running time.} An interval representation of $G$ and its
BFS layers can be computed in
$O(n+|E|)$ time~\cite{BoothLueker1976}.
For each nonempty block $D$, the threshold
in Theorem~\ref{thm:local} satisfies
\[
\qo(D)=\ceil{\frac{\nu_D}{\delta}}
\le\ceil{\frac{\lvs}{\delta}}
=O(\epsilon^{-2}).
\]
Hence, by Theorem~\ref{thm:local},
a local watching system for $D$ can be
computed in
$
2^{O(\epsilon^{-4})}
\nd^3\log(\nd+1)
$
time.
For every fixed shift $s$, the blocks
in $\mathcal D_s$ partition $V$.
Therefore,
\[
\sum_{D\in\mathcal D_s}
\nd^3\log(\nd+1)
\le
\log(n+1)
\left(\sum_{D\in\mathcal D_s}\nd\right)^3
=n^3\log(n+1).
\]

The set $M$ of representatives of
inclusion-maximal intervals and the
values $\rho(v)$, for all $v\in V$,
can be computed once in $O(n^2)$ time
by pairwise comparisons of intervals.

For each shift, the local anchors
$\mathcal A(D)$ of every block
$D\in\mathcal D_s$ can then be obtained
from the values $\rho(v)$, for $v\in D$.
The supports of all vertices in $D$ and
a dominating local anchor for each of its
BFS layers can be computed in $O(\nd^2)$
time by testing interval intersections.
Since the blocks partition $V$, the total
preprocessing time per shift is
\[
O\left(\sum_{D\in\mathcal D_s}\nd^2\right)
=O(n^2).
\]

Since there are $\lvs=O(1/\epsilon)$ shifts
and
$
\lvs\,2^{O(\epsilon^{-4})}
=2^{O(\epsilon^{-4})},
$
the overall running time is
$2^{O(\epsilon^{-4})}n^3\log(n+1)$.
\end{proof}

\section{Hardness of approximation}
\label{sec:hardness}
In this section, we complement the positive
results for interval graphs by establishing
hardness of approximation results for two
other graph classes.

We prove that the Watching System problem
is APX-hard on split graphs and APX-complete
on bipartite graphs of maximum degree three.
More precisely, we establish NP-hardness
of approximation within any factor smaller
than $1+1/260$ and $1+1/396$, respectively.
Consequently, the problem admits no PTAS
on either graph class unless
$\mathrm{P}=\mathrm{NP}$.

Both hardness results are established
through L-reductions from Minimum Vertex
Cover, in the sense of Papadimitriou and
Yannakakis~\cite{PapadimitriouYannakakis1991}.

We also present a polynomial-time
$(\Delta+2)/3$-approximation algorithm
for graphs of maximum degree $\Delta\ge1$,
yielding a linear-time $5/3$-approximation
algorithm for subcubic graphs.

Throughout this section, $\tau(G)$ denotes
the minimum cardinality of a vertex cover
of $G$.

\subsection{Inapproximability on split graphs}
\label{subsec:split}

A graph is a \emph{split graph} if its
vertex set can be partitioned into a clique
and an independent set.
Recall that every split graph is chordal.

The NP-hardness results for the Watching
System problem on chordal and bipartite
graphs established in~\cite{CordascoEtAl2026}
rely on a reduction from Dominating Set
using tree gadgets.

Here, we introduce an approximation-preserving
reduction from Minimum Vertex Cover that
produces split graphs and allows us to
establish an explicit inapproximability bound.

Let $G=(V,E)$ be a graph with no
isolated vertices, where $n=|V|$ and
$m=|E|$.
We construct a split graph $\Lambda(G)$
as follows.

\begin{definition}
\label{def:split}
Given a graph $G=(V,E)$, we construct
the split graph $\Lambda(G)$ with vertex
set $K\cup I$, where
\[
\begin{aligned}
K&=V\cup\{x_e:e\in E\},\\
I&=\{s_e,p_e:e\in E\}.
\end{aligned}
\]
The vertices of $K$ form a clique, and
the vertices of $I$ form an independent set.
For every edge $e=uv\in E$, the vertex
$s_e$ is adjacent to $u$, $v$, and $x_e$,
while $p_e$ is adjacent only to $x_e$.
\end{definition}

\begin{figure}[ht]
\centering
\begin{tikzpicture}[
  kv/.style={
    circle,fill=black,inner sep=0pt,
    minimum size=5pt
  },
  iv/.style={
    circle,draw=black,fill=white,
    inner sep=0pt,minimum size=5pt
  },
  every label/.style={font=\small},
  gedge/.style={line width=0.6pt}
]


\begin{scope}[shift={(-0.3,0)}]

  \node[kv,label=below:$u$]
    (gu) at (0,0) {};
  \node[kv,label=below:$v$]
    (gv) at (1.6,0) {};
  \node[kv,label=below:$w$]
    (gw) at (3.2,0) {};

  \draw[gedge] (gu) -- (gv) -- (gw);

  \node[font=\small] at (1.6,-2.2)
    {(a) $G$};

\end{scope}


\begin{scope}[shift={(6.2,0)}]

  \draw[rounded corners=9pt,
        fill=gray!15,draw=gray!60]
    (-0.75,-0.35) rectangle (7.15,0.35);

  \node[font=\small,gray!70!black,
        anchor=west] at (7.25,0) {$K$};

  \node[kv,label={[label distance=1pt]left:$u$}]
    (u) at (0,0) {};

  \node[kv,label={[label distance=0pt]left:$x_{uv}$}]
    (xuv) at (1.6,0) {};

  \node[kv,label={[label distance=1pt]below:$v$}]
    (v) at (3.2,0) {};

  \node[kv,label={[label distance=0pt]left:$x_{vw}$}]
    (xvw) at (4.8,0) {};

  \node[kv,label={[label distance=1pt]right:$w$}]
    (w) at (6.4,0) {};


  \node[iv,label=below:$s_{uv}$]
    (suv) at (1.6,-1.25) {};

  \node[iv,label=below:$s_{vw}$]
    (svw) at (4.8,-1.25) {};

  \draw[gedge]
    (suv) -- (u)
    (suv) -- (xuv)
    (suv) -- (v);

  \draw[gedge]
    (svw) -- (v)
    (svw) -- (xvw)
    (svw) -- (w);


  \node[iv,label=above:$p_{uv}$]
    (puv) at (1.6,1.35) {};

  \node[iv,label=above:$p_{vw}$]
    (pvw) at (4.8,1.35) {};

  \draw[gedge] (xuv) -- (puv);
  \draw[gedge] (xvw) -- (pvw);

  \node[font=\small] at (3.2,-2.2)
    {(b) $\Lambda(G)$};

\end{scope}

\end{tikzpicture}
\caption{
(a) The path $G$ with vertex set
$V=\{u,v,w\}$ and edge set $E=\{uv,vw\}$.
(b) The split graph $\Lambda(G)$ obtained
from $G$ by the construction of
Definition~\ref{def:split}.
The shaded region represents the clique
$K$, whose internal edges are omitted
for clarity.
}
\label{fig:split}
\end{figure}
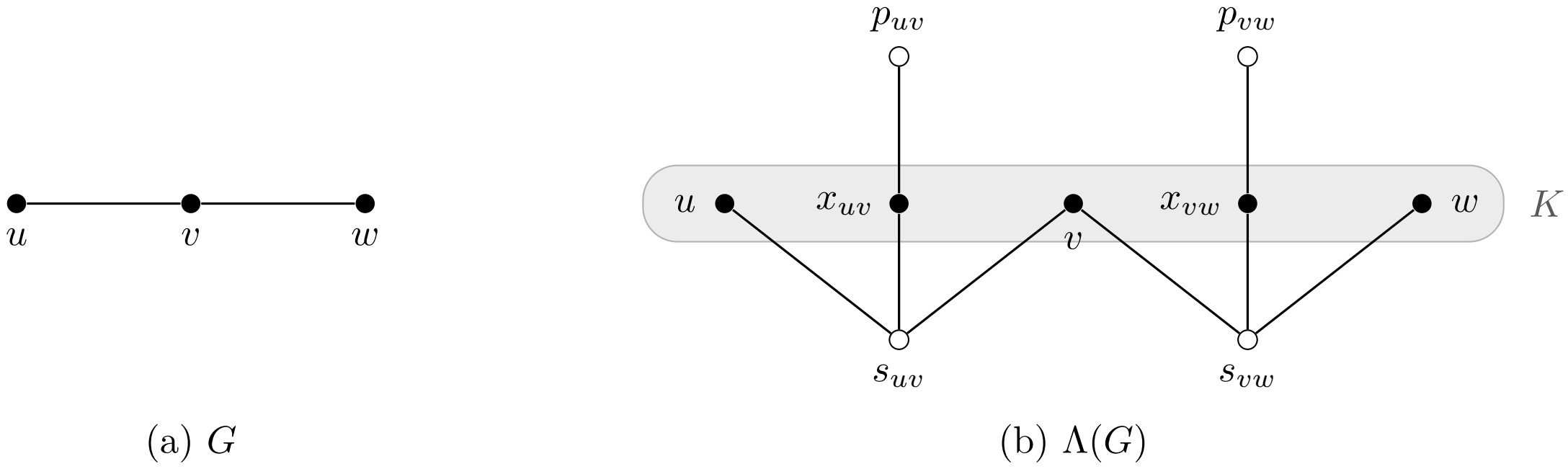

Clearly, $\Lambda(G)$ is a split graph
with $n+3m$ vertices and can be constructed
in polynomial time.
Figure~\ref{fig:split} illustrates the
construction.

\begin{lemma}
\label{lem:split-gadget}
Let $G=(V,E)$ be a graph with $m\ge5$
edges and no isolated vertices.
Then
\[
\OPT(\Lambda(G))=\tau(G)+m.
\]
Moreover, given any watching system $\WS$
of $\Lambda(G)$, one can compute in
polynomial time a vertex cover of $G$
of cardinality at most $|\WS|-m$.
\end{lemma}

\begin{proof}
We first prove that
$\OPT(\Lambda(G))\le\tau(G)+m$.

Let $C$ be a minimum vertex cover of $G$.
Place one watcher $w_u$ at each vertex
$u\in C$ and one watcher $y_e$ at each
vertex $x_e$, for every $e\in E$.
Thus, the total number of watchers is
$\tau(G)+m$.

We assign labels to the vertices of
$\Lambda(G)$ as follows.

\begin{enumerate}[label=(\alph*)]

\item
For every $e\in E$, assign to $p_e$
the label
\[
L(p_e)=\{y_e\}.
\]

\item
For every $e=uv\in E$, choose an endpoint
$u\in C$ and assign to $s_e$ the label
\[
L(s_e)=\{y_e,w_u\}.
\]

\item
Assign to every vertex of $K$ a distinct
subset of cardinality at least two of
the set
\[
Y=\{y_e:e\in E\}.
\]

\end{enumerate}

We verify that the above assignment is
feasible.
By construction, all labels are nonempty
and compatible with the watcher locations.
In particular, since $K$ is a clique,
every watcher in $Y$ can observe all
vertices of $K$.

There are $2^m-1-m$ subsets of $Y$
of cardinality at least two.
Since $G$ has no isolated vertices,
$n\le2m$, and hence, for $m\ge5$,
\[
2^m-1-m\ge3m\ge n+m=|K|.
\]
Consequently, the labels in (c) can be
chosen pairwise distinct.
Such labels can be generated in polynomial
time by enumerating the subsets in increasing
order of cardinality until $|K|$ admissible
labels have been obtained.

The labels in (a) are pairwise distinct
singletons, while those in (b) are pairwise
distinct since each contains a different
watcher from $Y$.
Moreover, every label in (b) contains
a watcher located in $V$, whereas the
labels in (c) contain only watchers
from $Y$ and have cardinality at least two.
Thus, labels belonging to different types
cannot coincide.

The corresponding watching zones yield
a watching system of cardinality at most
$\tau(G)+m$.

\medskip
We now prove the reverse inequality.

Let $\WS$ be any watching system of
$\Lambda(G)$.
For every $e\in E$ and every
$z\in\{s_e,p_e\}$, we have
\[
N_{\Lambda(G)}[z]
\subseteq N_{\Lambda(G)}[x_e].
\]
Hence, any watcher located at $z$ can
be relocated to $x_e$ without changing
its zone.
After all relocations, discard any duplicates.
The resulting system has at most $|\WS|$ watchers,
all located in $K$. In the following count, $|\WS|$
denotes the size of the original system.

Let $c(x_e)$ denote the number of watchers
located at $x_e$, and let $S\subseteq V$
be the set of vertices of $G$ hosting
at least one watcher.
Moreover, let
\[
E_S=\{uv\in E:u,v\notin S\}
\]
be the set of edges not covered by $S$.

Since $p_e$ is adjacent only to $x_e$,
its label can contain only watchers
located at $x_e$.
Hence,
\[
c(x_e)\ge1
\qquad\text{for every }e\in E.
\]

Furthermore, if $e=uv\in E_S$, neither
$u$ nor $v$ hosts a watcher.
Consequently, the labels of both $s_e$
and $p_e$ can contain only watchers
located at $x_e$.
Since these labels must be nonempty and
distinct, we have
\[
c(x_e)\ge2
\qquad\text{for every }e\in E_S.
\]

It follows that
\[
\begin{aligned}
|\WS|
&\ge |S|+\sum_{e\in E}c(x_e)\\
&\ge |S|+(m-|E_S|)+2|E_S|\\
&=|S|+m+|E_S|.
\end{aligned}
\]

Adding to $S$ one endpoint of each edge
in $E_S$ yields, in polynomial time,
a vertex cover $C$ of $G$ satisfying
\[
|C|\le |S|+|E_S|\le|\WS|-m.
\]
In particular, applying this construction
to an optimal watching system gives
$
\tau(G)\le\OPT(\Lambda(G))-m.
$

Together with the upper bound, this yields
$
\OPT(\Lambda(G))=\tau(G)+m.
$
\end{proof}

We now use Lemma~\ref{lem:split-gadget}
to establish the following hardness result.

\begin{theorem}
\label{thm:split}
The Watching System problem is APX-hard
on split graphs and NP-hard to approximate
within any factor smaller than $1+1/260$
on this graph class.
Consequently, the problem admits no PTAS
on split or chordal graphs unless
$\mathrm{P}=\mathrm{NP}$.
\end{theorem}

\begin{proof}
We first establish the explicit
inapproximability bound.
Minimum Vertex Cover is NP-hard to
approximate within any factor smaller
than $53/52$ on $4$-regular
graphs~\cite{ChlebikChlebikova2006}.

Let $G$ be a $4$-regular graph with
$n$ vertices and $m=2n$ edges.
Since $n\ge5$, we have $m\ge10$,
and Lemma~\ref{lem:split-gadget} applies.
Since every vertex covers at most four
edges, we have $\tau(G)\ge m/4$.
By Lemma~\ref{lem:split-gadget},
\begin{equation}
\OPT(\Lambda(G))
=\tau(G)+m
\le5\tau(G).
\label{eq:split-opt-bound}
\end{equation}

Moreover, given any watching system $\WS$
of $\Lambda(G)$, the same lemma allows
us to compute in polynomial time a vertex
cover $C$ of $G$ satisfying
\begin{equation}
\begin{aligned}
|C|-\tau(G)
&\le|\WS|-m-\tau(G)\\
&=|\WS|-\OPT(\Lambda(G)).
\end{aligned}
\label{eq:split-recovery}
\end{equation}

Hence, the construction is an L-reduction
with constants $\alpha=5$ and $\beta=1$.

Suppose that a polynomial-time algorithm
returns a watching system $\WS$ of
$\Lambda(G)$ satisfying
\[
|\WS|\le(1+\eta)\OPT(\Lambda(G)).
\]
By \eqref{eq:split-opt-bound} and
\eqref{eq:split-recovery}, we obtain
\[
\begin{aligned}
|C|
&\le\tau(G)+|\WS|-\OPT(\Lambda(G))\\
&\le\tau(G)+\eta\OPT(\Lambda(G))\\
&\le(1+5\eta)\tau(G).
\end{aligned}
\]
If $\eta<1/260$, then
\[
1+5\eta<1+\frac{5}{260}
=\frac{53}{52},
\]
contradicting the inapproximability of
Minimum Vertex Cover on $4$-regular
graphs unless $\mathrm{P}=\mathrm{NP}$.

To establish APX-hardness, we apply the
same construction to cubic graphs, on
which Minimum Vertex Cover is
APX-complete~\cite{AlimontiKann2000}.
Every nonempty cubic graph has at least six edges and no
isolated vertices, so Lemma~\ref{lem:split-gadget} applies.
Since $m\le3\tau(G)$, we obtain
\[
\OPT(\Lambda(G))
=\tau(G)+m\le4\tau(G).
\]
Since the recovery bound
\eqref{eq:split-recovery} also holds for
cubic graphs, the construction is an
L-reduction with constants $\alpha=4$
and $\beta=1$, establishing APX-hardness
on split graphs.

Finally, since every split graph is chordal,
the inapproximability bound extends to
chordal graphs.
\end{proof}

\medskip
\noindent
\textbf{Open question.}
The general-graph greedy algorithm
of~\cite{CordascoEtAlSSRN2026} gives an $O(\log n)$
approximation on split graphs.

Whether the problem belongs to APX on
split graphs remains open.

\subsection{APX-completeness on subcubic bipartite graphs}
\label{subsec:degree3}

We now establish the APX-completeness of
the Watching System problem on bipartite
graphs of maximum degree three.

Our starting point is the construction
introduced by Auger et al.\
in~\cite[Theorem~12]{AugerEtAl2013}
to prove NP-completeness on planar graphs
of maximum degree three.
We show that this construction yields an
L-reduction from Minimum Vertex Cover on
cubic graphs, providing both APX-hardness
and an explicit inapproximability bound.
We also present a polynomial-time
$(\Delta+2)/3$-approximation algorithm
for graphs of maximum degree $\Delta\ge1$.
In particular, this yields a linear-time
$5/3$-approximation algorithm for
subcubic graphs.

\begin{figure}[ht]
\centering
\begin{tikzpicture}[
  bv/.style={circle,fill=black,inner sep=0pt,minimum size=5pt},
  wv/.style={circle,draw=black,fill=white,inner sep=0pt,minimum size=5pt},
  every label/.style={font=\small},
]
\begin{scope}[scale=1]
\begin{scope}[scale=0.8]
  \node[bv,label=below left:$x$]  (gx) at (0,0)      {};
  \node[bv,label=below right:$y$] (gy) at (2.6,0)    {};
  \node[bv,label=above:$z$]       (gz) at (1.3,2.25) {};
  \draw (gx) -- (gy) -- (gz) -- (gx);
  \node[font=\small] at (1.3,-1.95) {(a) $G$};
\end{scope}


\begin{scope}[shift={(5.4,-0.3)},scale=0.8]
  \node[bv,label=below left:$x$]  (x) at (0,0) {};
  \node[bv,label=below right:$y$] (y) at (3.4,0) {};
  \node[bv,label=above:$z$]       (z) at (1.7,2.95) {};
  \node[wv,label={[font=\small]above:$a_{xy}$}]        (axy) at (1.7,0)      {};
  \node[bv,label={[font=\small]right:$b_{xy}$}]        (bxy) at (1.7,-0.85)  {};
\node[wv,label={[font=\small,xshift=-4pt]below:$a_{yz}$}]
  (ayz) at (2.55,1.475) {};
  \node[bv,label={[font=\small]right:$b_{yz}$}]        (byz) at (3.29,1.905) {};
  \node[wv,label={[font=\small,xshift=5pt]below:$a_{xz}$}]  (axz) at (0.85,1.475) {};
  \node[bv,label={[font=\small]left:$b_{xz}$}]         (bxz) at (0.11,1.905) {};
  \draw (x) -- (axy) -- (y)  (axy) -- (bxy);
  \draw (y) -- (ayz) -- (z)  (ayz) -- (byz);
  \draw (x) -- (axz) -- (z)  (axz) -- (bxz);
  \node[font=\small] at (1.7,-1.65) {(b) $\Phi(G)$};
\end{scope}
\end{scope}
\end{tikzpicture}
\caption{(a) The triangle $G$ with
$V=\{x,y,z\}$; (b) the corresponding graph
$\Phi(G)$. Black and white vertices represent
the two classes
$V\cup\{b_{xy}:xy\in E\}$ and
$\{a_{xy}:xy\in E\}$, respectively,
of the bipartition of $\Phi(G)$. \label{fig:SG}}
\end{figure}
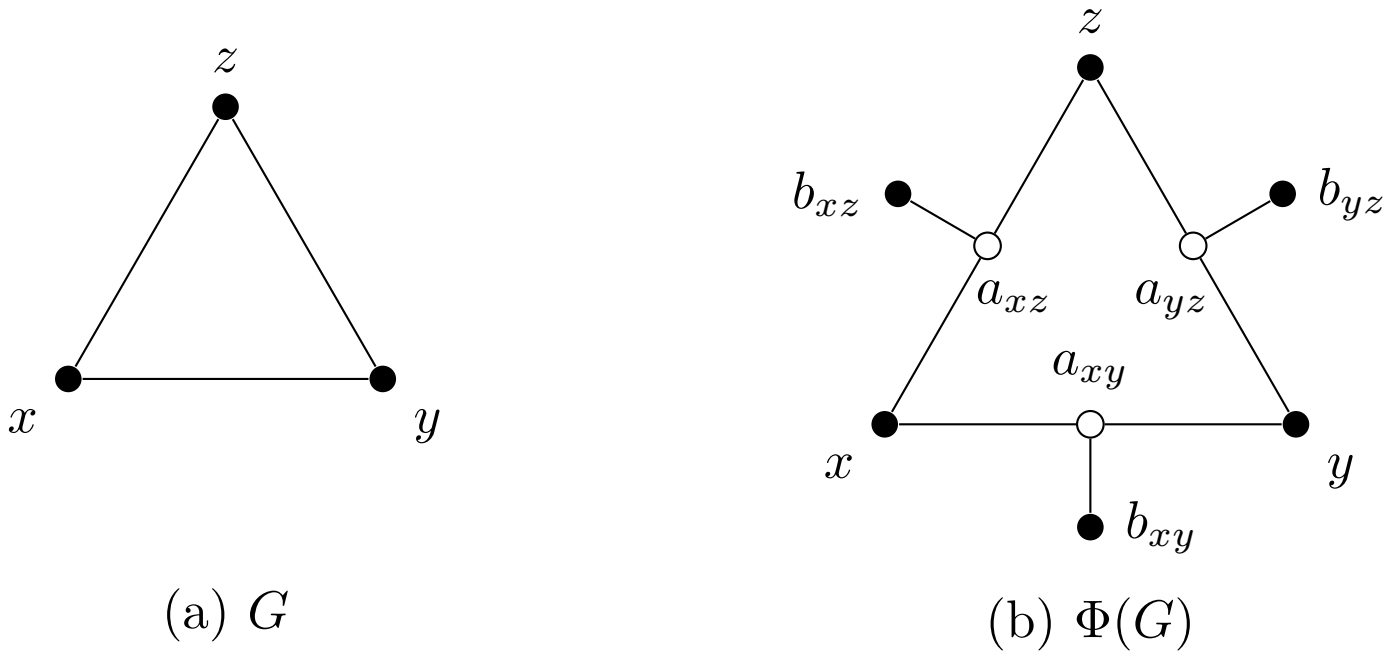

Let $G=(V,E)$ be a graph with $n$ vertices,
$m\ge1$ edges, and maximum degree $\Delta$.
Construct $\Phi(G)$ by replacing each edge
$xy\in E$ with the path $x-a_{xy}-y$
and attaching a leaf $b_{xy}$ to $a_{xy}$.
Figure~\ref{fig:SG} illustrates the construction.

The graph $\Phi(G)$ has $n+2m$ vertices and
$3m$ edges. Each original vertex $x\in V$
is adjacent precisely to the vertices
$a_{xy}$, for $y\in N_G(x)$.
Each vertex $a_{xy}$ has degree three,
while every $b_{xy}$ is a leaf.
Hence, $\Delta(\Phi(G))=\max\{3,\Delta\}$.
Moreover, $\Phi(G)$ is bipartite, with
bipartition
\[
V\cup\{b_{xy}\mid xy\in E\}
\quad\text{and}\quad
\{a_{xy}\mid xy\in E\}.
\]

\begin{lemma}
\label{lem:gadget}
Let $G=(V,E)$ be a graph with minimum degree
at least two, and let $m=|E|$. Then $\OPT(\Phi(G))=\tau(G)+m.$
Moreover, given any watching system $\WS$ of
$\Phi(G)$, one can compute in polynomial time
a vertex cover of $G$ of size at most $|\WS|-m$.
\end{lemma}

\begin{proof}
We first prove that
$\OPT(\Phi(G))\le\tau(G)+m$.

Let $C$ be a minimum vertex cover of $G$.
For every $x\in C$, place a watcher
$w_x$ at $x$, and for every $xy\in E$,
place a watcher $w_{xy}$ at $a_{xy}$.
In both cases, the zone of the watcher
is the entire closed neighborhood of
its location in $\Phi(G)$.

We refer to the watchers $w_x$, for
$x\in C$, as \emph{vertex watchers},
and to the watchers $w_{xy}$, for
$xy\in E$, as \emph{edge watchers}.
Let $\WS$ denote the resulting set of
$\tau(G)+m$ watchers.

By construction, the labels of the
vertices of $\Phi(G)$ are
\begin{align*}
L_{\WS}(b_{xy})
&=\{w_{xy}\},\\
L_{\WS}(a_{xy})
&=\{w_{xy}\}\cup
\{w_z:z\in\{x,y\}\cap C\},\\
L_{\WS}(x)
&=\{w_{xy}:y\in N_G(x)\}
\cup
\begin{cases}
\{w_x\} & \text{if }x\in C,\\
\emptyset & \text{otherwise}.
\end{cases}
\end{align*}

We show that these labels are nonempty
and pairwise distinct.

The labels of the leaves $b_{xy}$ are
pairwise distinct singletons.
Since $C$ covers every edge $xy\in E$,
the label of $a_{xy}$ contains at least
one vertex watcher and exactly one edge
watcher, namely $w_{xy}$.
Hence, these labels are pairwise distinct
and differ from those of the leaves.

Every original vertex $x\in V$ has degree
at least two in $G$.
Thus, its label contains at least two
edge watchers and therefore differs from
the labels of all vertices $a_{xy}$
and $b_{xy}$.

Finally, two distinct original vertices
share at most one incident edge.
Since each of them has degree at least two,
their sets of incident edges, and hence
their labels, are distinct.

Consequently, $\WS$ is a watching system
for $\Phi(G)$ and
\[
\OPT(\Phi(G))\le|\WS|=\tau(G)+m.
\]

\medskip
We now prove the reverse inequality.

Let $\WS$ be any watching system of
$\Phi(G)$, and let $S\subseteq V$ be
the set of original vertices hosting
at least one watcher.
Moreover, let
$
E_S=\{xy\in E:x,y\notin S\}
$
be the set of edges not covered by $S$.

For every edge $xy\in E$, let
$
V_{xy}=\{a_{xy},b_{xy}\}.
$
These sets are pairwise disjoint.
Since the leaf $b_{xy}$ can be observed
only by watchers located in $V_{xy}$,
at least one watcher must be located
in each such set.

Furthermore, if $xy\in E_S$, neither
$x$ nor $y$ hosts a watcher.
Thus, both $a_{xy}$ and $b_{xy}$ can be
observed only by watchers located in
$V_{xy}$.
Since their labels must be nonempty and
distinct, at least two watchers must be
located in $V_{xy}$.

Consequently,
\[
|\WS|
\ge |S|+(m-|E_S|)+2|E_S|
=|S|+m+|E_S|.
\]

Adding to $S$ one endpoint of each edge
in $E_S$ yields, in polynomial time,
a vertex cover $C$ of $G$ satisfying
$
|C|\le |S|+|E_S|\le|\WS|-m.
$
In particular, applying this construction
to an optimal watching system gives
$
\tau(G)\le\OPT(\Phi(G))-m.
$
Together with the upper bound, this yields
$
\OPT(\Phi(G))=\tau(G)+m.
$
\end{proof}

We now use Lemma~\ref{lem:gadget} to
establish the following hardness result.

\begin{theorem}
\label{thm:subcubic-hardness}
The Watching System problem is APX-hard
on bipartite graphs of maximum degree three
and NP-hard to approximate within any
factor smaller than $1+1/396$ on this
graph class.
\end{theorem}

\begin{proof}
Minimum Vertex Cover is APX-complete on
cubic graphs~\cite{AlimontiKann2000}
and NP-hard to approximate within any
factor smaller than
$100/99$~\cite{ChlebikChlebikova2006}
on this graph class.

Let $G$ be a cubic graph with $n$ vertices
and $m=3n/2$ edges.
By construction, $\Phi(G)$ is bipartite
and has maximum degree three.

Since every vertex of $G$ covers at most
three edges, we have $\tau(G)\ge m/3$.
By Lemma~\ref{lem:gadget},
\begin{equation}
\OPT(\Phi(G))
=\tau(G)+m
\le4\tau(G).
\label{eq:subcubic-opt-bound}
\end{equation}

Moreover, given any watching system $\WS$
of $\Phi(G)$, the same lemma allows us
to compute in polynomial time a vertex
cover $C$ of $G$ satisfying
\begin{equation}
|C|-\tau(G)
\le|\WS|-m-\tau(G)
=|\WS|-\OPT(\Phi(G)).
\label{eq:subcubic-recovery}
\end{equation}

Thus, the construction is an L-reduction
with constants $\alpha=4$ and $\beta=1$,
establishing APX-hardness.

To derive the explicit inapproximability
bound, suppose that a polynomial-time
algorithm returns a watching system $\WS$
of $\Phi(G)$ satisfying
\[
|\WS|\le(1+\eta)\OPT(\Phi(G)).
\]
By \eqref{eq:subcubic-opt-bound} and
\eqref{eq:subcubic-recovery}, we obtain
\[
|C|
\le\tau(G)+|\WS|-\OPT(\Phi(G))
\le\tau(G)+\eta\OPT(\Phi(G))
\le(1+4\eta)\tau(G).
\]

If $\eta<1/396$, then
$1+4\eta<100/99$,
contradicting the inapproximability of
Minimum Vertex Cover on cubic graphs
unless $\mathrm{P}=\mathrm{NP}$.
\end{proof}

We next establish a general lower bound
on the watching number in terms of the
maximum degree of the graph.

\begin{lemma}
\label{lem:degree-lb}
Let $G$ be a graph with $n$ vertices and
maximum degree $\Delta$. Then
\[
\OPT(G)\ge
\ceil{\frac{2n}{\Delta+2}}.
\]
\end{lemma}

\begin{proof}
Let $\WS$ be a minimum watching system
for $G$, and let $k=|\WS|=\OPT(G)$.
Denote by $n_1$ the number of vertices
whose labels have cardinality one.

Since all labels are pairwise distinct,
we have $n_1\le k$.
Moreover, every other vertex has a label
of cardinality at least two.
Consequently,
\[
\sum_{v\in V}|L_{\WS}(v)|
\ge n_1+2(n-n_1)
=2n-n_1
\ge2n-k.
\]

On the other hand, the zone of each watcher
is contained in the closed neighborhood
of its location and therefore has
cardinality at most $\Delta+1$.
Double counting the pairs $(v,w)$ such
that $w\in L_{\WS}(v)$ gives
\[
\sum_{v\in V}|L_{\WS}(v)|
=\sum_{w\in\WS}|Z_w|
\le(\Delta+1)k.
\]

Combining the two inequalities yields
$
2n-k\le(\Delta+1)k,
$
and hence
\[
\OPT(G)=k\ge
\ceil{\frac{2n}{\Delta+2}}.
\]
\end{proof}

Our approximation algorithm combines
Lemma~\ref{lem:degree-lb} with two known
results on watching systems.

Auger et al.~\cite[Theorem~7]{AugerEtAl2013}
proved that every connected graph $G$
with $n\ge5$ vertices satisfies
\begin{equation}
\OPT(G)\le\floor{\frac{2n}{3}}.
\label{eq:auger-upper-bound}
\end{equation}

Moreover, Cordasco et al.%
~\cite[Theorem~5]{CordascoEtAl2025}
showed that, given a tree $T$ with $n$
vertices and maximum degree $\Delta$
and an integer $\beta\ge1$, a minimum
watching system for $T$ with at most
$\beta$ watchers at each vertex can be
computed in $O(n\Delta^3)$ time.
This algorithm also solves the unrestricted
Watching System problem on trees by setting
$\beta=\Delta+1$.

Indeed, in any graph $G$ of maximum degree
$\Delta$, a minimum watching system contains
at most $\Delta+1$ watchers at each vertex.
Otherwise, let $x$ be a vertex hosting more
than $\Delta+1$ watchers, and let
$U\subseteq N_G[x]$ be the union of their
zones.
Replacing these watchers with one watcher
$(x,\{v\})$ for each $v\in U$ preserves
coverage and separation. Each vertex of $U$ is identified
by its own new watcher, while vertices outside $U$ retain
their original labels.
As $|U|\le\Delta+1$, this contradicts the
optimality of the original watching system.

\begin{theorem}
\label{thm:degree-approx}
Let $G$ be a graph with $n$ vertices
and maximum degree $\Delta\ge1$.
A watching system of cardinality at most
\[
\frac{\Delta+2}{3}\OPT(G)
\]
can be computed in $O(n\Delta^3)$ time.
\end{theorem}

\begin{proof}
By additivity of the watching number over
connected components, we may assume that
$G$ is connected.
If $n\le4$, an optimal watching system
can be computed by exhaustive search in
constant time.
Hence, assume that $n\ge5$.

Compute a spanning tree $T$ of $G$
and an optimal watching system $\WS_T$
for $T$ using the algorithm
of~\cite[Theorem~5]{CordascoEtAl2025},
with $\beta=\Delta+1$.

Since $T$ is a spanning subgraph of $G$,
we have
\[
N_T[v]\subseteq N_G[v]
\qquad\text{for every }v\in V.
\]
Consequently, every watcher of $\WS_T$
can retain its location and its zone
in $G$.
Thus, $\WS_T$ is also a watching system
for $G$.

By \eqref{eq:auger-upper-bound} and
Lemma~\ref{lem:degree-lb}, we obtain
\[
|\WS_T|
=\OPT(T)
\le\floor{\frac{2n}{3}}
\le\frac{\Delta+2}{3}\OPT(G).
\]

A spanning tree of $G$ can be computed
in $O(n+|E|)$ time.
Since $\Delta(T)\le\Delta$, the total
running time is $O(n\Delta^3)$.
\end{proof}

\begin{corollary}
\label{cor:apx}
The Watching System problem is APX-complete
on bipartite graphs of maximum degree three.
Moreover, it admits a linear-time
$5/3$-approximation algorithm on all
graphs of maximum degree at most three.
\end{corollary}

\begin{proof}
By Theorem~\ref{thm:degree-approx},
the Watching System problem admits a
linear-time $5/3$-approximation algorithm
on graphs of maximum degree at most three
and hence belongs to APX on this graph class.
Together with
Theorem~\ref{thm:subcubic-hardness},
this establishes APX-completeness on
bipartite graphs of maximum degree three.
\end{proof}

\begin{remark}
More generally,
Theorem~\ref{thm:degree-approx} implies
that the Watching System problem belongs
to APX on every graph class of bounded
maximum degree.
\end{remark}

\paragraph{Scope and limitations of the reductions.}
We conclude this section by discussing
the applicability of our reductions to
other graph classes.

First, if $G$ contains a cycle of length
$c$, then $\Phi(G)$ contains an induced
cycle of length $2c\ge6$.
Since every cubic graph contains a cycle,
the hard instances constructed in the
proof of Theorem~\ref{thm:subcubic-hardness}
are not chordal.

Moreover, the transformation $\Phi$
preserves planarity.
However, since Minimum Vertex Cover admits
a PTAS on planar graphs~\cite{Baker1994},
the same reduction does not establish
APX-hardness on this graph class.

Another interesting class is that of
strongly chordal graphs, which lies
between interval graphs and chordal graphs.
Recall that a chordal graph is strongly
chordal if and only if it contains no
induced $k$-sun for any $k\ge3$%
~\cite{Farber1983}.

Our split-graph construction does not
establish hardness on strongly chordal
graphs.
Indeed, let
$u_1u_2\cdots u_ku_1$ be a cycle of $G$,
and let $e_i$ denote the edge joining
$u_i$ and $u_{i+1}$, with indices taken
modulo $k$.
The vertices
\[
\{u_1,\ldots,u_k\}
\cup
\{s_{e_1},\ldots,s_{e_k}\}
\]
induce a $k$-sun in $\Lambda(G)$.
Indeed, the vertices $u_1,\ldots,u_k$
form a clique, the vertices
$s_{e_1},\ldots,s_{e_k}$ form an
independent set, and each $s_{e_i}$
is adjacent to precisely $u_i$ and
$u_{i+1}$ within this induced subgraph.

Since every $4$-regular graph contains
a cycle, the hard instances constructed
in the proof of Theorem~\ref{thm:split}
are not strongly chordal.

\section{Conclusions and open problems}
\label{sec:conclusions}

We have presented an EPTAS for the Watching
System problem on interval graphs, improving
upon the previously known $2$-approximation
algorithm~\cite{CordascoEtAl2026}.

The main algorithmic contribution is the
combination of a polynomial-time relaxation
with a procedure that transforms its solutions
into feasible local watching systems at a
bounded additional cost.
When the optimal value of the relaxation is
sufficiently small, the local instance can
instead be solved exactly by enumerating
multiplicity vectors.
Combined with a decomposition based on BFS
layers and a shifting technique, these
ingredients yield an EPTAS with running time
$2^{O(\epsilon^{-4})}n^3\log(n+1)$.

We have also established explicit
inapproximability bounds for other graph
classes.
The Watching System problem is APX-hard
on split graphs and APX-complete on bipartite
graphs of maximum degree three.
On these two classes, respectively, it is NP-hard to
approximate the optimum within any factor below
$1+1/260$ and $1+1/396$.
Consequently, neither chordality nor bounded
maximum degree alone guarantees the existence
of a PTAS unless $\mathrm{P}=\mathrm{NP}$.
On the positive side, we have obtained a
$(\Delta+2)/3$-approximation algorithm for
graphs of maximum degree $\Delta\ge1$,
yielding a linear-time $5/3$-approximation
algorithm on subcubic graphs.

The main open question is whether an optimal watching system
can be computed in polynomial time on interval graphs.
As shown in the introduction, this is equivalent to asking
whether the problem admits an FPTAS on this class.
A related goal is to improve the dependence of the running
time of our EPTAS on $1/\epsilon$.

For split graphs, it remains open whether the problem
admits a constant-factor approximation. For strongly chordal
graphs and for planar graphs, the corresponding question
is whether a PTAS exists.

Finally, a natural question is whether the EPTAS extends to the
$\beta$-Watching System problem~\cite{CordascoEtAl2025}
on interval graphs, where each vertex can host at most
$\beta$ watchers. Relocating watchers to local anchors
may violate this constraint, as may combining local
systems that share an anchor.

\end{document}